\documentclass[aps,prb,twocolumn,10pt,amsmath,amssymb,notitlepage]{revtex4-1}
\usepackage[T1]{fontenc}
\usepackage{graphicx,booktabs}
\usepackage{newtxtext,newtxmath}
\usepackage{bm}
\usepackage{microtype}
\usepackage{xcolor}
\definecolor{crossref}{HTML}{145779}
\usepackage[unicode,colorlinks=true,linkcolor=crossref,citecolor=crossref,
            urlcolor=black,hypertexnames=false,bookmarksnumbered=true,
            pdfdisplaydoctitle=true]{hyperref}
\usepackage{bookmark}
\hypersetup{pdftitle={A Bosonic RVB theory of the spin dynamics of quantum antiferromagnets and its applications},
            pdfauthor={Ke-Wei Huang and Tao Li}}
\graphicspath{{figures/}}
\bibpunct{[}{]}{,}{n}{}{,}

\begin{document}

\title{A Bosonic RVB theory of the spin dynamics of quantum antiferromagnets and its applications}
\author{Ke-Wei Huang and Tao Li}
\email{litao_phys@ruc.edu.cn}
\affiliation{School  of Physics, Renmin University of China, Beijing 100872, P.R. China}

\begin{abstract}
A unified variational framework is developed to describe the spin dynamics of quantum antiferromagnets within the bosonic resonating valence bond (RVB) theory. Unlike the conventional Schwinger Boson mean-field theory (SBMFT), which fails quantitatively or even qualitatively in most cases as a result of the lack of boson rigidity, our variational theory based on Gutzwiller projection on the mean-field excitations of SBMFT provides an accurate description of the dynamical behaviors of the quantum antiferromagnets. Applying this framework to one-dimensional antiferromagnetic Heisenberg chains, we show that Gutzwiller projection restores the fundamental distinction between integer and half-odd-integer spins missed by conventional SBMFT. For integer-spin chains, our theory accurately reproduces the Haldane gap and the dispersion of coherent magnon modes below the spectral continuum. For half-odd-integer-spin chains, it yields a gapless continuum of excitations with no coherent magnon modes. Remarkably, the two classes approach the same semiclassical limit as $S\rightarrow\infty$ in different ways. As a preliminary application to two-dimensional systems, we investigate the spin-$1/2$ square-lattice Heisenberg antiferromagnet and successfully reproduce the roton-like minimum in the magnon dispersion near $\mathbf{q}=(\pi,0)$ and the accompanying transfer of spectral weight from the coherent magnon mode to the incoherent continuum, which starts directly from the magnon energy. We also discuss how this framework can be applied to address a broad range of other problems in quantum antiferromagnetism.
\end{abstract}

\maketitle

\section{Introduction}\label{sec:introduction}
Measurements of spin dynamics provide one of the most direct probes of the exotic quantum correlations in the ground states of quantum antiferromagnets. This is particularly true when the system hosts a paramagnetic ground state as a result of the enhanced fluctuation effect related to either low dimensionality or strong frustration effects. A semiclassical description generally fails to capture the essential features of the ground-state correlations. On the other hand, these exotic quantum correlations may leave distinctive fingerprints in the spin fluctuation spectrum. A striking example is the continuum of fractionalized spin excitations in quantum spin liquid systems~\cite{Han,Zhou}. More generally, a continuum of fractionalized spin excitations may persist even in the presence of long-range magnetic order, provided that the ordered moment is sufficiently reduced by quantum fluctuations~\cite{Piazza,Shao}. Such a continuum may also reorganize into a multi-magnon continuum, making it difficult to distinguish between these two physical pictures on the basis of the spectrum alone~\cite{Powalski,Shao}. An anomaly in the spin fluctuation spectrum may also manifest itself in the form of a dispersion anomaly of the magnon in a system with long-range magnetic order that is beyond the linear spin-wave theory prediction. The roton-like minima in the magnon dispersions of the two-dimensional quantum Heisenberg antiferromagnets defined on the square lattice (SQAFH)~\cite{Piazza} and the triangular lattice (TQAFH)~\cite{ZhengTri,Ito,FerrariTri} are the most significant examples. While such dispersion anomalies manifest themselves in the coherent magnon excitations, they are intimately related to the incoherent spectral continuum and, ultimately, to the exotic quantum correlations in the underlying ground state.

Predicting the spin dynamics of quantum antiferromagnets, however, remains a major theoretical challenge. In the regime of strong quantum fluctuations of interest here, the semiclassical picture underlying linear spin-wave theory (LSWT) becomes unreliable. To go beyond this semiclassical description, one typically resorts to various analytical approximations or numerical methods. Among the most widely used analytical approaches are the various large-$N$ approximations based on the resonating valence bond (RVB) picture~\cite{Anderson,Arovas,Read}. In these approaches, fractionalized degrees of freedom are introduced explicitly by expressing the spin operators in terms of either fermionic or bosonic slave particles~\cite{Arovas}. When the system realizes a deconfined ground state, these slave particles can emerge as genuine elementary excitations and contribute to the spectral continuum.

The slave-particle representation of the spin degrees of freedom, however, introduces a local gauge redundancy and becomes exact only when the local occupancy constraint on the slave particles is strictly enforced. Consequently, slave particles can be subject to the effect of strong gauge fluctuations~\cite{Read,Lee}. Whether the deconfined phases predicted by large-$N$ theories can survive in physical systems and whether fractionalized spin excitations can indeed be identified with deconfined slave particles remain subjects of considerable debate. For example, it has been argued that the elementary spinon excitations in the one-dimensional spin-$1/2$ antiferromagnetic Heisenberg chain, a paradigmatic quantum spin liquid, are more appropriately understood as topological domain walls than as deconfined slave particles~\cite{LiWall,MudryFradkin}. In the bosonic formulation, relaxing the local occupancy constraint in the large-$N$ approximation can lead to qualitatively incorrect predictions for the spin dynamics~\cite{ChandraColemanRitchey,ColemanChandra,GhioldiTrumper,ZhangLargeS,ZhangLi,Ordered}, as will be discussed in more detail in Sec.~\ref{sec:theory}.

Among the most widely used numerical approaches are exact diagonalization (ED), quantum Monte Carlo (QMC) simulations, and, more recently, methods based on matrix product or tensor network representations of the ground state and excited states. Each of these approaches, however, has its own limitations. ED is generally restricted to relatively small clusters, making it difficult to reliably infer the spin dynamics of the system in the thermodynamic limit. The QMC method, although numerically exact, faces two major challenges. The first is the notorious negative sign problem, which largely restricts the applicability of QMC to unfrustrated quantum magnets. The second concerns the problem of analytic continuation. More specifically, conventional QMC simulations yield dynamical correlation functions in imaginary time. Extracting real-frequency spectral information from such data requires numerical analytic continuation. This is an inherently ill-posed inverse problem owing to the exponential suppression of contributions from finite-energy excitations at large imaginary-time separations, rendering the reconstructed spectrum highly sensitive to statistical uncertainties in the QMC data~\cite{SAC}.

In methods based on matrix product or tensor network representations, the spin dynamics of quantum antiferromagnets is typically investigated either by simulating the real-time evolution of the system over a finite time interval~\cite{WhiteTime,WhiteAffleck} or by adopting some form of generalized single-mode approximation~\cite{MPS,ChiLiao}. In the former case, the loss of numerical accuracy at long times limits the accessible simulation time and hence the frequency resolution, making it difficult to resolve fine spectral features. In the latter case, the choice of the variational subspace may exclude important excitations. More generally, even when these purely numerical approaches yield highly accurate spectra, they often provide limited physical insight into the microscopic origin of the observed spectral features.

Variational approaches based on the RVB picture have long been used to study the ground-state properties of quantum antiferromagnets~\cite{Liang,CapriottiRVB,YunokiSorella,Ran} and have more recently been extended to the study of spin dynamics. Applications include the neutron resonance in cuprate superconductors~\cite{LiYang} and the spin excitation spectra of Heisenberg models on the one-dimensional chain~\cite{FerrariChain}, the triangular lattice~\cite{FerrariTri}, and the kagome lattice~\cite{ZhangKagome}. In these approaches, Gutzwiller projection is employed to enforce the local occupancy constraint that is relaxed in the large-$N$ mean-field treatment. In particular, the Gutzwiller-projected mean-field ground state of the large-$N$ theory is exploited as a variational approximation to the physical ground state of the quantum antiferromagnet. Rather than interpreting the slave particle directly as the fractionalized degree of freedom, we exploit the Gutzwiller-projected mean-field excited states of the large-$N$ theory to construct the variational subspace for describing the spin excitations. The dynamical behavior is then obtained by diagonalizing the model Hamiltonian in such a variational subspace within the framework of the generalized random phase approximation (GRPA)~\cite{LiYang}.

A major advantage of this approach is that it provides a physically transparent picture for the excitations in the spectrum. It also ensures internal consistency between the descriptions of the ground state and the spin dynamics through a set of spectral sum rules. In particular, both the zeroth and first frequency moments of the dynamical spin structure factor at each momentum are consistent with the corresponding expectation values in the variational ground state. As emphasized above, such a direct connection between the spin dynamics and the correlation pattern in the ground state is particularly valuable for understanding the microscopic origin of spectral anomalies and, conversely, for identifying exotic quantum correlations in the ground state through their signatures in the excitation spectrum.

Depending on the statistics of the slave particles used to represent the spin degrees of freedom, RVB theories can be broadly classified as fermionic or bosonic. Both formulations have enjoyed considerable success in the study of a wide range of quantum antiferromagnets. Among the most notable achievements of fermionic RVB theory is its highly accurate description of both the ground state and the spin dynamics of the one-dimensional spin-$1/2$ Heisenberg antiferromagnet~\cite{FerrariChain}. Bosonic RVB theory, in turn, has been particularly successful in describing the ground states of spin-$1/2$ Heisenberg antiferromagnets on the square lattice~\cite{Liang,ChenXiu} and the triangular lattice~\cite{ZhangLi}. The RVB approach has also provided valuable qualitative insights into some of the most strongly frustrated quantum antiferromagnets. Notable examples include the spin-$1/2$ kagome Heisenberg antiferromagnet, both at zero magnetic field~\cite{Ran} and in its magnetization plateau phases~\cite{Cheng}, and, more recently, the spin-$1/2$ Heisenberg antiferromagnet on the three-dimensional pyrochlore lattice~\cite{Astrakhantsev,Pyro,ChengPyro}.

Gutzwiller projection plays a crucial role in both formulations of RVB theory. On the one hand, by enforcing the local occupancy constraint on the slave particles, it restores the gauge invariance lost at the large-$N$ mean-field level and projects the mean-field states into the physical Hilbert space. On the other hand, Gutzwiller projection can transmute a slave particle into a topological excitation. For example, as shown by one of us~\cite{LiWall}, in the one-dimensional spin-$1/2$ antiferromagnetic Heisenberg chain, Gutzwiller projection transforms a fermionic slave particle into an antiphase domain wall with precisely the same topological character as the elementary spinon in the exact Bethe ansatz solution. We believe that this topological correspondence underlies the remarkable success of the variational fermionic RVB approach in providing a nearly exact description of the spin dynamics of the spin-$1/2$ Heisenberg chain~\cite{FerrariChain}.

Bosonic RVB theory offers several important advantages over its fermionic counterpart. First, it provides a natural description of the continuous evolution from a quantum paramagnetic phase to a magnetically ordered phase. More specifically, magnetic order can emerge naturally in bosonic RVB theory through the Bose condensation of spinons as the spinon excitation gap closes~\cite{Arovas}. On the other hand, to describe magnetic order within the fermionic RVB theory one typically has to explicitly break spin-rotational symmetry at the mean-field level. Even on the paramagnetic side of the transition, bosonic RVB theory naturally captures the growth of long-range spin correlations as the system approaches a magnetic ordering instability. Consequently, bosonic RVB theory generally provides a more accurate description of the ground state of a quantum antiferromagnet when the system either exhibits long-range magnetic order or lies in close proximity to a magnetically ordered phase. Interestingly, this is precisely the situation encountered in many quantum spin liquid candidates, whose putative spin liquid phases are often sandwiched between competing magnetically ordered phases~\cite{Zhou,J1J2}. We therefore expect bosonic RVB theory to offer significant advantages over its fermionic counterpart in the study of realistic quantum spin liquid candidates.

 Second, bosonic RVB theory can be readily extended to systems with arbitrary spin $S$, whereas conventional fermionic RVB formulations generally require the introduction of additional flavors of slave fermions to accommodate higher spins~\cite{LiuGround}. In the bosonic formulation, different values of $S$ can be accommodated simply by adjusting the local boson occupancy level. Bosonic RVB theory thus provides a unified framework for a systematic comparison of the properties of quantum antiferromagnets with different spin magnitudes. This advantage will be illustrated in detail below through our study of antiferromagnetic Heisenberg chains.

Despite its physical appeal, however, bosonic RVB theory has been used far less extensively than its fermionic counterpart in the study of quantum antiferromagnets. In particular, while the GRPA approach has been widely employed within the fermionic RVB framework to investigate the spin dynamics of various quantum antiferromagnets~\cite{FerrariChain,FerrariSq,FerrariTri,Honey,ZhangKagome}, to the best of our knowledge, no analogous calculation has been attempted within the bosonic RVB framework. The primary obstacle lies in the substantial difference in the computational complexity of simulating the two types of RVB wave functions. More specifically, evaluating the amplitude of a fermionic RVB state typically reduces to computing the determinant or the Pfaffian of a matrix, both of which can be evaluated at a computational cost that scales polynomially with the matrix dimension. In contrast, evaluating the corresponding amplitude of a bosonic RVB state generally requires computing the permanent of a matrix, for which the computational cost scales exponentially with the matrix dimension~\cite{TayMotrunich}.

In this work, we develop a variational theory of the spin dynamics of quantum antiferromagnets within the bosonic RVB framework. Our approach closely follows the GRPA scheme that we previously developed within the fermionic RVB framework~\cite{LiYang}. We apply this approach to investigate the spin dynamics of antiferromagnetic Heisenberg chains with different spin magnitudes $S$. As a preliminary application to two-dimensional systems, we also investigate the spin-$1/2$ Heisenberg antiferromagnet on the square lattice. We find that bosonic RVB theory provides a remarkably accurate description of both the ground-state properties and the spin dynamics of these systems.

The remainder of this paper is organized as follows. In Sec.~\ref{sec:theory}, we present the general framework of bosonic RVB theory for quantum antiferromagnets. In Sec.~\ref{sec:algorithms}, we describe the Monte Carlo algorithms. In Sec.~\ref{sec:results}, we present our results for the antiferromagnetic Heisenberg chains and the spin-$1/2$ SQAFH. Finally, in Sec.~\ref{sec:conclusion}, we summarize our main results and discuss possible extensions and further applications of our theory. Appendices~\ref{sec:sum-rules} and~\ref{sec:numerics} give the spectral sum rules and a summary of the numerical results.

\section{The bosonic RVB theory of quantum antiferromagnets}\label{sec:theory}
\subsection{The bosonic RVB ground state}
The Hamiltonian of the model studied in this work has the form
\begin{equation}\label{eq:heisenberg}
H=J\sum_{\langle i,j\rangle}\mathbf{S}_{i}\cdot \mathbf{S}_{j},
\end{equation}
in which $\mathbf{S}_{i}$ denotes the quantum spin on site $i$, and $J$ is the antiferromagnetic Heisenberg exchange coupling between nearest neighboring sites. The bosonic RVB theory starts from the Schwinger Boson representation of the spin operator~\cite{Arovas},
\begin{equation}\label{eq:schwinger}
\mathbf{S}_{i}=\frac{1}{2}\sum_{\alpha,\beta}b^{\dagger}_{i,\alpha}\bm{\sigma}_{\alpha,\beta}b_{i,\beta}.
\end{equation}
Here $\alpha=\pm1$ is the spin index of the spinon operator, and $\bm{\sigma}$ is the usual Pauli matrix. The Bosonic spinon operator should satisfy the constraint of
\begin{equation}\label{eq:constraint}
\sum_{\alpha}b^{\dagger}_{i,\alpha}b_{i,\alpha}=2S
\end{equation}
to reproduce correctly the spin algebra. In terms of the spinon representation, the Heisenberg Hamiltonian can be rewritten as
\begin{equation}\label{eq:exchange}
H=-J\sum_{\langle i,j\rangle}(\hat{A}^{\dagger}_{i,j}\hat{A}_{i,j}-S^{2}),
\end{equation}
in which
\begin{equation}\label{eq:singlet}
\hat{A}_{i,j}=\frac{1}{\sqrt{2}}(b_{i,\uparrow}b_{j,\downarrow}-b_{i,\downarrow}b_{j,\uparrow})
\end{equation}
annihilates a pair of spinons on sites $i$ and $j$ in the singlet channel. This suggests the mean-field decoupling of $H$ in terms of the following RVB order parameter
\begin{equation}\label{eq:bond-order}
A_{i,j}=\langle\hat{A}_{i,j}\rangle
\end{equation}
The mean-field Hamiltonian now takes the form of
\begin{equation}\label{eq:mf-hamiltonian}
H_{\mathrm{MF}}=-J\sum_{\langle i,j\rangle}(A^{*}_{i,j}\hat{A}_{i,j}+A_{i,j}\hat{A}^{\dagger}_{i,j})+\lambda\sum_{i,\alpha}b^{\dagger}_{i,\alpha}b_{i,\alpha}
\end{equation}
in which $\lambda$ is the chemical potential introduced to make sure that the Boson number constraint in Eq.~\eqref{eq:constraint} is satisfied on average. The theory built on such a mean-field decoupling is called the Schwinger Boson mean-field theory (SBMFT) of quantum antiferromagnets~\cite{AuerbachBook}.

To keep our discussion general, we will not specify the form of the RVB order parameter $A_{i,j}$, which is also called the mean-field ansatz in the literature. $H_{\mathrm{MF}}$ can be taken into the diagonal form
\begin{equation}\label{eq:mf-diagonal}
H_{\mathrm{MF}}=\sum_{n,\alpha}E_{n}\beta^{\dagger}_{n,\alpha}\beta_{n,\alpha}
\end{equation}
through the following paraunitary transformation
\begin{equation}\label{eq:bogoliubov}
\begin{aligned}
b_{i,\uparrow}&=\sum_{n}(u_{i,n}\beta_{n,\uparrow}+v_{i,n}\beta^{\dagger}_{n,\downarrow})\\
b^{\dagger}_{i,\downarrow}&=\sum_{n}(-v^{*}_{i,n}\beta_{n,\uparrow}+u^{*}_{i,n}\beta^{\dagger}_{n,\downarrow})
\end{aligned}
\end{equation}
whose inverse reads
\begin{equation}\label{eq:inverse-transform}
\begin{aligned}
\beta_{n,\uparrow}&=\sum_{i}(u^{*}_{i,n}b_{i,\uparrow}+v_{i,n}b^{\dagger}_{i,\downarrow})\\
\beta^{\dagger}_{n,\downarrow}&=\sum_{i}(-v^{*}_{i,n}b_{i,\uparrow}+u_{i,n}b^{\dagger}_{i,\downarrow})
\end{aligned}
\end{equation}
To preserve the canonical bosonic commutation relations, the transformation coefficients $u_{i,n}$ and $v_{i,n}$ must satisfy the following orthonormality conditions
\begin{equation}\label{eq:canonical}
\begin{aligned}
\sum_{n}(u^{*}_{i,n}u_{j,n}-v^{*}_{i,n}v_{j,n})&=\delta_{i,j}\\
\sum_{n}(u_{i,n}v_{j,n}+v_{i,n}u_{j,n})&=0
\end{aligned}
\end{equation}

The mean-field ground state of the system is defined by
\begin{equation}\label{eq:vacuum}
\beta_{n,\alpha}|\mathrm{G}\rangle=0
\end{equation}
for all $n$ and $\alpha$. It can be shown that $|\mathrm{G}\rangle$ takes the form of the coherent state of bosonic spinon pairs
\begin{equation}\label{eq:pair-state}
|\mathrm{G}\rangle=\mathcal{N}\exp\left(\sum_{i,j}a(i,j)\hat{A}^{\dagger}_{i,j}\right)|0\rangle
\end{equation}
Here $|0\rangle$ is the vacuum of bare spinons and $\mathcal{N}$ is a normalization factor. We note that the pair wave function $a(i-j)$ is odd with respect to the exchange of $i$ and $j$.
The RVB order parameter $A_{i,j}$ is determined from the self-consistent condition in Eq.~\eqref{eq:bond-order}, which takes the more explicit form of
\begin{equation}\label{eq:bond-consistency}
A_{i,j}=\langle\mathrm{G}|\hat{A}_{i,j}|\mathrm{G}\rangle=\frac{1}{\sqrt{2}}\sum_{n}(u_{j,n}v_{i,n}-u_{i,n}v_{j,n})
\end{equation}
Equation~\eqref{eq:bond-consistency} must be solved together with the local boson number constraint, which is enforced only on average at the mean-field level,
\begin{equation}\label{eq:mean-constraint}
2S=\langle\mathrm{G}|\sum_{\alpha}b^{\dagger}_{i,\alpha}b_{i,\alpha}|\mathrm{G}\rangle=2\sum_{n}|v_{i,n}|^{2}
\end{equation}

SBMFT has achieved partial success in describing the ground-state properties of quantum antiferromagnets. For example, it correctly predicts Néel order in the ground state of the spin-$1/2$ square-lattice Heisenberg antiferromagnet with a predicted staggered magnetization remarkably close to the QMC estimate~\cite{Sandvik26}. Despite this encouraging agreement, SBMFT suffers from substantial quantitative and, in some cases, even qualitative deficiencies in describing ground-state properties. For example, for the spin-$1/2$ SQAFH, SBMFT predicts a nearest-neighbor spin correlation of
\begin{equation}\label{eq:square-mf-bond}
\langle \mathbf{S}_{i}\cdot \mathbf{S}_{j}\rangle_{\mathrm{MF}}\simeq-0.5028.
\end{equation}
This is approximately $3/2$ times the QMC estimate of $-0.3347209285(35)$~\cite{Sandvik26}. This discrepancy can be attributed primarily to the unphysical fluctuations in the local spinon number. Indeed, for a spin-rotationally invariant mean-field ground state, SBMFT violates the local spin sum rule by precisely a factor of $3/2$. More specifically, we have
\begin{equation}\label{eq:local-sum-rule}
\begin{aligned}
\langle \mathbf{S}_{i}^2\rangle_{\mathrm{MF}}&=S(S+1)+\frac{1}{4}\langle (n_{i}-2S)^2\rangle_{\mathrm{MF}}\\
&=\frac{3}{2}S(S+1),
\end{aligned}
\end{equation}
where $\hat n_i=\sum_{\alpha}b_{i,\alpha}^{\dagger}b_{i,\alpha}$ denotes the local boson number operator. As we will see below, the failure of SBMFT to capture ground-state spin correlations can also be qualitative. A particularly striking example is its complete failure to capture the nonlocal string order in the $S=1$ antiferromagnetic Heisenberg chain~\cite{denNijs,WhiteHuse}, a hallmark of the symmetry-protected topological Haldane phase~\cite{Haldane,Pollmann}.

An accurate description of ground-state spin correlations is essential for a reliable prediction of the spin fluctuation spectrum \(S(\mathbf{q},\omega)\), since the two are related through the following momentum-resolved sum rule
\begin{equation}\label{eq:static-sum-rule}
\int d\omega S(\mathbf{q},\omega)=S(\mathbf{q})
\end{equation}
in which $S(\mathbf{q})$ denotes the static spin structure factor evaluated in the ground state.  Although the introduction of the correction factor of $3/2$ in the spin correlation is intuitively appealing, such a simple correction can hardly be expected to remedy all the deficiencies of SBMFT. Nevertheless, the origin of the correction factor clearly highlights the importance of the local boson occupancy constraint. A central message of this work is that, once this constraint is strictly enforced, bosonic RVB theory can provide a remarkably accurate description of both the ground-state properties and the spin dynamics of quantum antiferromagnets. The bosonic RVB state, which serves as our variational ground state, is constructed by applying the Gutzwiller projection to the mean-field ground state and takes the form
\begin{equation}\label{eq:projected-state}
|\mathrm{RVB}\rangle=\mathrm{P}_{\mathrm{G}}|\mathrm{G}\rangle\propto\mathrm{P}_{\mathrm{G}}\left(\sum_{i,j}a(i,j)\hat{A}^{\dagger}_{i,j}\right)^{NS}|0\rangle
\end{equation}
in which $\mathrm{P}_{\mathrm{G}}$ is the Gutzwiller projection operator that enforces the boson occupancy constraint in Eq.~\eqref{eq:constraint}. We note that, within the variational framework, the pair amplitudes $a(i,j)$ can themselves be treated as variational parameters and need not be restricted to those generated by any particular short-range RVB mean-field ansatz.

\subsection{Spin fluctuation spectrum above the RVB ground state}
\subsubsection{Failure of the SBMFT in predicting dynamical properties}
SBMFT faces fundamental difficulties in describing the spin dynamics of quantum antiferromagnets. These difficulties become particularly pronounced in the magnetically ordered phase, although its predictions for the spin dynamics in the paramagnetic phase are also problematic.

 In the absence of spinon condensation, the mean-field spin fluctuation spectrum of a quantum antiferromagnet consists entirely of a continuum of two-spinon excitations. More specifically, the action of the spin-flip operator
\begin{equation}\label{eq:spin-flip}
s^{+}_{\mathbf{q}}=\frac{1}{N}\sum_{\mathbf{k}}b^{\dagger}_{\mathbf{k+q},\uparrow}b_{\mathbf{k},\downarrow}
\end{equation}
on the mean-field ground state $|\mathrm{G}\rangle$ generates a pair of spinons with parallel spins,
\begin{equation}\label{eq:flip-expansion}
s^{+}_{\mathbf{q}}|\mathrm{G}\rangle=\sum_{m\ge n}M_{m,n}(\mathbf{q})\beta^{\dagger}_{m,\uparrow}\beta^{\dagger}_{n,\uparrow}|\mathrm{G}\rangle
\end{equation}
in which
\begin{equation}\label{eq:flip-amplitude}
M_{m,n}(\mathbf{q})=\frac{1}{N}\sum_{\mathbf{k}}[u^{*}_{\mathbf{k+q},m}v_{\mathbf{k},n}+u^{*}_{\mathbf{k+q},n}v_{\mathbf{k},m}]
\end{equation}
Here $u_{\mathbf{k},n}$ and $v_{\mathbf{k},n}$ are the Fourier transforms of $u_{i,n}$ and $v_{i,n}$, respectively. We have assumed that the spinons remain uncondensed so that the Bogoliubov coefficients $u_{i,n}$ and $v_{i,n}$ are well defined. The dynamical spin structure factor per site follows immediately from the above spectral decomposition [Eq.~\eqref{eq:flip-expansion}],
\begin{equation}\label{eq:mf-spectrum}
S(\mathbf{q},\omega)=N\sum_{m\ge n} |M_{m,n}(\mathbf{q})|^{2}\delta(\omega-E_{m}-E_{n})
\end{equation}

In the presence of a spinon condensate, a coherent mode would emerge at the lower edge of the two-spinon continuum. This mode arises from processes in which one of the two spinons is drawn from the condensate. For simplicity, we assume that $H_{\mathrm{MF}}$ preserves the translational symmetry and that the spinon spectrum consists of a single branch $E_{\mathbf{k}}$. If the spinons condense at $\mathbf{k}=0$, then
\begin{equation}\label{eq:condensate-spectrum}
S(\mathbf{q},\omega)=C_{\mathbf{q}}\delta(\omega-E_{\mathbf{q}})+S_{\mathrm{continuum}}(\mathbf{q},\omega)
\end{equation}
Here $C_{\mathbf{q}}$ denotes the spectral weight of the coherent mode and is proportional to the squared modulus of the spinon condensate amplitude at $\mathbf{k}=\mathbf{0}$. The second term, $S_{\mathrm{continuum}}(\mathbf{q},\omega)$, describes the contribution from pairs of noncondensed spinons. Such a coherent mode has often been interpreted as the magnon mode in the magnetically ordered phase. Indeed, for the spin-1/2 SQAFH, the dispersion of the coherent mode obtained in this way coincides with the LSWT result including the leading Oguchi correction from magnon interactions~\cite{Auerbach,Oguchi}.

Despite its apparent appeal, the identification of this coherent mode with a physical magnon raises several fundamental difficulties. First, the spontaneous breaking of spin-rotation symmetry in the magnetically ordered phase gives rise to gapless Goldstone modes in the transverse channel at the magnetic ordering wave vector. The longitudinal mode, which corresponds to fluctuations in the magnitude of the ordered moment, is generally expected to remain gapped. SBMFT, however, predicts gapless modes in both the transverse and longitudinal channels at the ordering wave vector~\cite{ZhangLi,Ordered}. Second, in the presence of noncollinear magnetic order, such as the $120^{\circ}$ order in the TQAFH, the magnon velocity is generally expected to depend on the polarization of the excitation. More specifically, magnons with predominantly in-plane and out-of-plane polarizations propagate with different velocities. In the mean-field description considered here, the uncondensed spinons are decoupled from the condensate and do not acquire the corresponding polarization dependence~\cite{ZhangLargeS}. Third, SBMFT can predict spurious low-energy modes with quadratic dispersion in frustrated quantum antiferromagnets. For example, in the TQAFH, an additional mode with quadratic dispersion emerges around the $K$ and $K'$ points of the Brillouin zone. The gap of this spurious mode vanishes as $S\to\infty$~\cite{ZhangLargeS,ZhangLi}, illustrating the failure of SBMFT to recover the correct semiclassical spectrum for noncollinear order~\cite{ChandraColemanRitchey,ColemanChandra}.

As discussed in Ref.~\cite{ZhangLi}, the problems with SBMFT in predicting the correct dynamical behavior of the magnetically ordered phase can be attributed to the relaxation of the local spinon occupancy constraint at the mean-field level. The resulting unphysical fluctuations in the local spinon number undermine the rigidity of the physical spin degrees of freedom. Consequently, SBMFT admits dynamical fluctuations that have no counterparts in the physical spin Hilbert space~\cite{Mezio2012}. In particular, the lack of bosonic rigidity is directly responsible for the emergence of a gapless mode in the longitudinal channel at the ordering wave vector. It is also indirectly related to the emergence of the spurious quadratic mode around the $K$ and $K'$ points and the absence of coupling between the uncondensed spinons and the spinon condensate. As we discussed above, the latter is responsible for the erroneous prediction of an isotropic magnon dispersion for the TQAFH. Indeed, in the absence of such a coupling the coherent mode at the lower edge of the two-spinon continuum still describes individual spinons, even though it is propagating in the background of a spinon condensate that it does not couple to. It is thus qualitatively different from the collective fluctuations of the ordered moment and cannot be understood as a true magnon excitation. In this sense, the agreement between SBMFT and LSWT regarding the magnon dispersion of the SQAFH should be regarded as fortuitous.

Importantly, these problems with the SBMFT extend beyond the magnetically ordered phase. In SBMFT, magnetic order develops through the condensation of the bosonic spinon. As a continuous magnetic ordering transition is approached from the paramagnetic side within SBMFT, the spinon gap closes and the spin correlation length diverges. We therefore expect the spin fluctuation spectrum of a quantum paramagnet in close proximity to a magnetic ordering instability to retain many of the characteristic features of the magnetically ordered phase. Thus the underlying deficiencies associated with the violation of the local occupancy constraint on the spinon persist in both phases. Indeed, the SBMFT still predicts a spurious quadratic mode around the $K$ and $K'$ points for the TQAFH even if we tune the system into the paramagnetic phase~\cite{ZhangLi}. More generally, by treating spinons as noninteracting quasiparticles, SBMFT fails to capture the dynamical consequences of the local occupancy constraint. The residual interactions between spinons arising from this constraint can qualitatively alter the distribution of spectral weight within the two-spinon continuum. In particular, they can shift the excitation thresholds, induce the formation of spinon bound states, and give rise to singularities at the continuum edges. As we will see below, these effects are particularly pronounced in antiferromagnetic Heisenberg chains.

\subsubsection{Spin dynamics in the projected variational subspace}
The preceding discussion suggests that the failure of SBMFT to describe the spin dynamics of quantum antiferromagnets can be attributed primarily to the relaxation of the local spinon occupancy constraint. We therefore expect that, as in the case of ground-state properties, strictly enforcing this constraint within bosonic RVB theory will substantially improve the description of spin dynamics. A promising way to achieve this goal is to extend the GRPA scheme previously developed within the fermionic RVB framework~\cite{LiYang} to bosonic RVB theory. Here, GRPA stands for either the generalized random phase approximation or the Gutzwiller-projected random phase approximation. In this approach, a variational subspace for excitations is constructed by applying the Gutzwiller projector to the corresponding mean-field excited states. The dynamical spectrum is then obtained by diagonalizing the model Hamiltonian within this variational subspace. A key advantage of this variational construction is that, at each momentum, both the zeroth and first frequency moments of the calculated spectrum are consistent with the corresponding expectation values evaluated in the Gutzwiller-projected ground state.

The GRPA theory starts from the following expansion
 \begin{equation}\label{eq:projected-flip}
\begin{aligned}
s^{+}_{\mathbf{q}}|\mathrm{RVB}\rangle&=s^{+}_{\mathbf{q}}\mathrm{P}_{\mathrm{G}}|\mathrm{G}\rangle\\
&=\mathrm{P}_{\mathrm{G}}s^{+}_{\mathbf{q}}|\mathrm{G}\rangle\\
&=\mathrm{P}_{\mathrm{G}}\sum_{m\ge n}M_{m,n}(\mathbf{q})\beta^{\dagger}_{m,\uparrow}\beta^{\dagger}_{n,\uparrow}|\mathrm{G}\rangle\\
&=\sum_{m\ge n}M_{m,n}(\mathbf{q})\mathrm{P}_{\mathrm{G}}\beta^{\dagger}_{m,\uparrow}\beta^{\dagger}_{n,\uparrow}|\mathrm{G}\rangle\\
&=\sum_{\alpha}\Phi_{\alpha}(\mathbf{q})|\alpha\rangle=|\Phi\rangle
\end{aligned}
\end{equation}
Here, for notational convenience, we introduce a composite index \(\alpha=(m,n)\) and define
\begin{equation}\label{eq:projected-basis}
|\alpha\rangle=\mathrm{P}_{\mathrm{G}}\beta^{\dagger}_{m,\uparrow}\beta^{\dagger}_{n,\uparrow}|\mathrm{G}\rangle
\end{equation}
 $|\alpha\rangle$ is a Gutzwiller-projected mean-field excitation and $\Phi_{\alpha}=M_{m,n}(\mathbf{q})$ denotes the expansion coefficient of the bare excitation in such a strongly correlated basis. In deriving Eq.~\eqref{eq:projected-flip}, we have made use of the linearity of the Gutzwiller projector and the fact that it commutes with the spin-flip operator, namely, $[s^{+}_{\mathbf{q}},\mathrm{P}_{\mathrm{G}}]=0$.

Although the mean-field two-spinon excitations $\beta^{\dagger}_{m,\uparrow}\beta^{\dagger}_{n,\uparrow}|\mathrm{G}\rangle$ are mutually orthogonal, the projected states $|\alpha\rangle$ are generally nonorthogonal and may even be linearly dependent. We are thus led to the following generalized eigenvalue problem,
\begin{equation}\label{eq:gevp}
\sum_{\alpha'}H_{\alpha,\alpha'}\phi^{k}_{\alpha'}=E_{k}\sum_{\alpha'}O_{\alpha,\alpha'}\phi^{k}_{\alpha'}
\end{equation}
in which
\begin{equation}\label{eq:matrices}
\begin{aligned}
H_{\alpha,\alpha'}&=\langle \alpha|H|\alpha'\rangle\\
O_{\alpha,\alpha'}&=\langle \alpha|\alpha'\rangle
\end{aligned}
\end{equation}
are the Hamiltonian matrix elements and the overlap matrix elements in this strongly correlated basis. $E_{k}$ denotes the $k$th eigenvalue of the system. $\phi^{k}$ denotes the corresponding eigenvector and satisfies the following orthonormal condition
\begin{equation}\label{eq:metric}
\sum_{\alpha,\alpha'}[\phi^{k}_{\alpha}]^{*}O_{\alpha,\alpha'}\phi^{k'}_{\alpha'}=\delta_{k,k'}
\end{equation}

The dynamical structure factor of the system is given by
\begin{equation}\label{eq:spectrum}
S(\mathbf{q},\omega)=\sum_{k}|\langle \phi^{k} |\Phi \rangle|^{2}\delta(\omega-(E_{k}-E_{g}))
\end{equation}
Here $|\phi^{k}\rangle=\sum_{\alpha}\phi^{k}_{\alpha}|\alpha\rangle$ and $E_{g}$ is the variational ground-state energy estimated from $|\mathrm{RVB}\rangle$, which is assumed to be normalized. From the orthonormal condition between the eigenstates $|\phi^{k}\rangle$ [Eq.~\eqref{eq:metric}], it is straightforward to show that such a spectrum satisfies the following momentum-resolved spectral weight sum rule
\begin{equation}\label{eq:zeroth-moment}
I=\int d\omega S(\mathbf{q},\omega)=\sum_{k}|\langle \phi^{k} |\Phi \rangle|^{2}=\langle\Phi|\Phi\rangle=S_{\mathbf{q}}
\end{equation}
in which
\begin{equation}\label{eq:static-weight}
S_{\mathbf{q}}=\langle\Phi|\Phi\rangle=\langle\mathrm{RVB}|s^{-}_{\mathbf{-q}}s^{+}_{\mathbf{q}}|\mathrm{RVB}\rangle
\end{equation}
is the static spin structure factor at momentum $\mathbf{q}$. In addition, it can be shown that the center of gravity of the spin fluctuation spectrum computed in this way satisfies
\begin{equation}\label{eq:first-moment}
\frac{\int \omega S(\mathbf{q},\omega) d\omega  }{\int S(\mathbf{q},\omega) d\omega}=\frac{\langle\Phi|H|\Phi\rangle}{\langle\Phi|\Phi\rangle}-E_{g}
\end{equation}
Detailed derivations of Eqs.~\eqref{eq:zeroth-moment} and~\eqref{eq:first-moment} are presented in Appendix~\ref{sec:sum-rules}.

\section{Numerical algorithms for simulating the bosonic RVB ground state and the spin fluctuation spectrum}\label{sec:algorithms}
\subsection{Simulation of the bosonic RVB ground state}
The bosonic RVB ground state can be simulated using the variational Monte Carlo (VMC) sampling in either the orthogonal Ising basis or the nonorthogonal valence bond basis. In the Ising basis, we write
\begin{equation}\label{eq:ising-expansion}
|\mathrm{RVB}\rangle=\sum_{R}\psi(R)|R\rangle
\end{equation}
in which $|R\rangle$ denotes an Ising basis vector and $\psi(R)$ is the corresponding wave function amplitude. It is given by
\begin{equation}\label{eq:permanent}
\psi(R)=\frac{1}{\sqrt{\prod_{i}n_{i,\uparrow}!n_{i,\downarrow}!}}\mathrm{Per}[\mathbf{M}(R)]
\end{equation}
up to an overall normalization factor. Here $\mathbf{M}(R)$ is an $NS\times NS$ matrix whose matrix element is $M_{k,l}(R)=a(i_{k},j_{l})$. $\mathrm{Per}[\mathbf{M}(R)]$ denotes its permanent. $n_{i,\alpha}$ denotes the number of spinons with spin $\alpha$ at site $i$. $\{i_{1},\ldots,i_{NS}\}$ and $\{j_{1},\ldots,j_{NS}\}$ denote the indices of the up-spin and down-spin bosons in the Ising configuration. With this expansion, the variational energy of $|\mathrm{RVB}\rangle$ can be expressed as
\begin{equation}\label{eq:energy-local}
E_{g}=\langle E_{\mathrm{loc}}\rangle=\frac{\sum_{R}|\psi(R)|^{2}E_{\mathrm{loc}}(R)}{\sum_{R}|\psi(R)|^{2}}
\end{equation}
in which the local energy $E_{\mathrm{loc}}(R)$ is given by
\begin{equation}\label{eq:ising-local}
E_{\mathrm{loc}}(R)=\sum_{R'}\langle R|H|R'\rangle\frac{\psi(R')}{\psi(R)}
\end{equation}
To optimize the bosonic RVB state, we also need the gradient of the variational ground-state energy. For any given real variational parameter $\eta$, we have
\begin{equation}\label{eq:derivative}
\frac{\partial E_{g}}{\partial \eta}=2\mathrm{Re}[\langle \frac{\partial \ln \psi^{*}}{\partial \eta}E_{\mathrm{loc}}\rangle-E_{g}\langle \frac{\partial \ln \psi^{*}}{\partial \eta}\rangle]
\end{equation}
The submatrix permanent involved in the computation of $\frac{\partial\psi}{\partial \eta}$ can be obtained alongside the original permanent. More specifically, we have
\begin{equation}\label{eq:cofactor}
\frac{\partial}{\partial \eta}\mathrm{Per}[\mathbf{M}]=\sum_{i,j}\frac{\partial M_{i,j}}{\partial \eta}\mathrm{Per}[\mathbf{M}^{i,j}]
\end{equation}
in which $\mathbf{M}^{i,j}$ denotes the $(NS-1)\times (NS-1)$ submatrix of $\mathbf{M}$ with its $i$-th row and $j$-th column removed.

However, the computational cost of evaluating a matrix permanent grows exponentially with system size. Even with the most efficient version of Ryser's algorithm supplemented with the Gray code trick, the computational cost of the permanent of an $n\times n$ matrix is still of order $n2^{n}$~\cite{Permanent}. We therefore restrict the Ising-basis sampling to small systems and use the results to check the loop-gas simulation discussed below.

We now turn to the Monte Carlo sampling of the bosonic RVB state in the nonorthogonal valence bond basis~\cite{Liang,Beach,Loop}. The expansion of the bosonic RVB state in this basis reads
\begin{equation}\label{eq:vb-expansion}
|\mathrm{RVB}\rangle=\sum_{D}\psi_{D}|D\rangle
\end{equation}
where $|D\rangle$ denotes a valence bond configuration consisting of a product of $NS$ spin-singlet pairs,
\begin{equation}\label{eq:vb-config}
|D\rangle=\mathcal{S}\prod_{ k=1}^{NS}|(i_{k},j_{k})\rangle
\end{equation}
in which $|(i_{k},j_{k})\rangle$ denotes the spin singlet of two spin-$1/2$ constituents located respectively at sites $i_{k}$ and $j_{k}$. $\mathcal{S}$ denotes the symmetrization of the $2S$ constituents on each site, which reduces to the identity operation when $S=1/2$. The wave function amplitude $\psi_{D}$ is given by the product of the RVB amplitudes
\begin{equation}\label{eq:vb-amplitude}
\psi_{D}=\prod_{k=1}^{NS}a(i_{k},j_{k})
\end{equation}
The expectation value of the Hamiltonian can be expressed in the valence bond basis as
\begin{equation}\label{eq:vb-energy}
\begin{aligned}
E_{g}&=\frac{\langle\mathrm{RVB}|H|\mathrm{RVB}\rangle}{\langle\mathrm{RVB}|\mathrm{RVB}\rangle}\\
&=\frac{\sum_{D,D'}\psi^{*}_{D}\psi_{D'}\langle D|H|D'\rangle}{\sum_{D,D'}\psi^{*}_{D}\psi_{D'}\langle D|D'\rangle}\\
&=\frac{\sum_{D,D'}W(D,D')E_{\mathrm{loc}}(D,D')}{\sum_{D,D'}W(D,D')}
\end{aligned}
\end{equation}
Here
\begin{equation}\label{eq:vb-weight}
W(D,D')=\psi^{*}_{D}\psi_{D'}\langle D|D'\rangle
\end{equation}
and
\begin{equation}\label{eq:vb-local}
E_{\mathrm{loc}}(D,D')=\frac{\langle D|H|D'\rangle}{\langle D|D'\rangle}
\end{equation}

For simplicity, we illustrate the loop-gas algorithm for the $S=1/2$ case, in which each site participates in exactly one valence bond in a given configuration. Superimposing two valence bond configurations $D$ and $D'$ generates a transition graph consisting of nonintersecting closed loops. Each loop consists of alternating bonds from $D$ and $D'$. Assuming that the valence bonds are consistently oriented so that all overlaps are positive, each closed loop of length $l$ contributes a factor of $2^{1-l/2}$ to the overlap~\cite{Beach}. Since the sum of the lengths of all loops is equal to $N$, we have
\begin{equation}\label{eq:loop-overlap}
\langle D|D'\rangle=2^{L_{\mathrm{loop}}-N/2}
\end{equation}
Here $L_{\mathrm{loop}}$ denotes the number of closed loops in the transition graph. The local estimator of the Heisenberg exchange term~\cite{Beach,Loop} is given by
\begin{equation}\label{eq:loop-estimator}
\frac{\langle D|\mathbf{S}_{i}\cdot\mathbf{S}_{j}|D'\rangle}{\langle D|D'\rangle}=\frac{3}{4}\left\{\begin{array}{c}\epsilon_{i,j}, \ \ \ i, j \in\ same \ loop \\0, \  \ \ otherwise\end{array}\right.
\end{equation}
Here $\epsilon_{i,j}=1$ if sites $i$ and $j$ are separated by an even number of bonds along the loop, and $\epsilon_{i,j}=-1$ if sites $i$ and $j$ are separated by an odd number of bonds along the loop.

The gradient of the variational ground-state energy can be readily evaluated from the derivatives of the RVB pair amplitudes with respect to the variational parameters. More specifically, we have
\begin{equation}\label{eq:loop-gradient}
\frac{\partial E_{g}}{\partial \eta}=2\mathrm{Re}[\langle \frac{\partial \ln \psi^{*}}{\partial \eta}E_{\mathrm{loc}}\rangle-E_{g}\langle \frac{\partial \ln \psi^{*}}{\partial \eta}\rangle]
\end{equation}
where the statistical averages are now taken over pairs of valence bond configurations $D$ and $D'$ with weight $W(D,D')$. In practice, we can also use the RVB amplitude $a(i,j)$ itself as the variational parameter. The computation of $\frac{\partial \ln \psi}{\partial \eta}$ then becomes extremely simple. More specifically, in the case when the RVB amplitudes $a(i,j)$ are real variables, we have
\begin{equation}\label{eq:multiplicity}
\frac{\partial \ln \psi_{D}}{\partial a(i,j)}=\frac{n_{i,j}(D)}{a(i,j)}
\end{equation}
in which $n_{i,j}(D)$ denotes the number of times that $a(i,j)$ appears in the product of $\psi_{D}$. The generalization to the case when the RVB amplitude is complex is straightforward.

In general, the weight $W(D,D')$ entering the Monte Carlo sampling is not necessarily nonnegative. The algorithm is thus generally susceptible to the negative sign problem, which can severely restrict the accessible system sizes. In this work, we focus on unfrustrated quantum antiferromagnets defined on bipartite lattices, for which the bosonic RVB states considered here admit sign-problem-free sampling. More specifically, by orienting all valence bonds from sublattice $A$ to sublattice $B$, we ensure that the overlap between any two valence bond configurations is positive. With this convention, the RVB amplitudes $\psi_D$ can be chosen to be real and nonnegative, consistent with the Marshall sign rule for the ground state~\cite{Marshall}. It then follows from Eq.~\eqref{eq:vb-weight} that $W(D,D')\geq 0$ for all pairs of valence bond configurations.

We note that an understanding of the spin dynamics of unfrustrated quantum antiferromagnets remains an interesting and challenging problem. Prominent examples in this respect include the evolution of the spin dynamics of Heisenberg chains with increasing $S$, the spectral anomalies in the SQAFH~\cite{Piazza} and the Heisenberg antiferromagnet on the honeycomb lattice (HQAFH)~\cite{Honey,SalaK}, and, more recently, the quantum critical dynamics near deconfined quantum critical points in $J-Q$-type models~\cite{SandvikJQ,JQ}. Furthermore, even for frustrated quantum antiferromagnets, the variational ground state may still admit a sign-problem-free sampling over a substantial portion of the phase diagram. A prominent example in this respect is the spin-$1/2$ $J_{1}-J_{2}$ Heisenberg model on the square lattice~\cite{BeachMaster,BeccaCapriotti2011,J1J2}.

The loop-gas algorithm can be readily extended to higher-spin systems~\cite{Wierschem}. The most direct approach is to represent each physical spin $S$ as the fully symmetric sum of $2S$ virtual spin-$1/2$ constituents,
\begin{equation}\label{eq:virtual-spin}
\mathbf{S}_{i}=\sum^{2S}_{\mu=1}\mathbf{s}_{i,\mu}
\end{equation}
Each site now participates in $2S$ valence bonds, distinguished by a virtual flavor index $\mu$. We note that the virtual flavor indices at the two ends of a given valence bond need not be identical. The projection to the spin-$S$ subspace is realized by symmetrization over the virtual flavor index $\mu$ at each site. As a result, one needs to sum over all $(2S)!$ different permutations between the possible branchings of the closed loops in the transition graph at each site. However, we can avoid an explicit enumeration of such permutations by enlarging the sampling space from $(D,D')$ to $(D,D',\{\pi_{i}\})$, in which $\{\pi_{i}\}$ denotes the permutations at each site. Apart from such a modification, the generalization of the loop-gas algorithm to higher-spin systems is straightforward. The details of this modification can be found in Ref.~\cite{Wierschem}.

\subsection{Simulation of the spin fluctuation spectrum on the bosonic RVB ground state}
The main challenge in computing the spin fluctuation spectrum of the RVB ground state within the GRPA lies in the efficient evaluation of the Hamiltonian matrix elements $H_{\alpha,\alpha'}$ and the overlap matrix elements $O_{\alpha,\alpha'}$ [Eq.~\eqref{eq:matrices}]. As in the simulation of the RVB ground state, these matrix elements can be evaluated by Monte Carlo sampling in either the orthogonal Ising basis or the nonorthogonal valence bond basis.

To compute the Hamiltonian matrix and the overlap matrix, we rewrite the basis vector in Eq.~\eqref{eq:projected-basis} as
\begin{equation}\label{eq:basis-expansion}
\begin{aligned}
|\alpha\rangle&=\mathrm{P}_{\mathrm{G}}\beta^{\dagger}_{m,\uparrow}\beta^{\dagger}_{n,\uparrow}|\mathrm{G}\rangle\\
&=\sum_{i,j}u_{i,m}u_{j,n}\mathrm{P}_{\mathrm{G}}b^{\dagger}_{i,\uparrow}b^{\dagger}_{j,\uparrow}|\mathrm{G}\rangle\\
&+\sum_{i,j}u_{i,m}v^{*}_{j,n}\mathrm{P}_{\mathrm{G}}b^{\dagger}_{i,\uparrow}b_{j,\downarrow}|\mathrm{G}\rangle\\
&+\sum_{i,j}v^{*}_{i,m}u_{j,n}\mathrm{P}_{\mathrm{G}}b_{i,\downarrow}b^{\dagger}_{j,\uparrow}|\mathrm{G}\rangle\\
&+\sum_{i,j}v^{*}_{i,m}v^{*}_{j,n}\mathrm{P}_{\mathrm{G}}b_{i,\downarrow}b_{j,\downarrow}|\mathrm{G}\rangle
\end{aligned}
\end{equation}
Using the fact that
\begin{equation}\label{eq:commutator}
[b_{i,\downarrow},\sum_{i',j}a(i',j)\hat{A}^{\dagger}_{i',j}]=\sqrt{2}\sum_{j}a(j,i)b^{\dagger}_{j,\uparrow}
\end{equation}
we know
\begin{equation}\label{eq:boson-identity}
\begin{aligned}
b_{i,\downarrow}|\mathrm{G}\rangle&=b_{i,\downarrow}\exp(\sum_{i,j}a(i,j)\hat{A}^{\dagger}_{i,j})|0\rangle\\
&=\sqrt{2}\sum_{j}a(j,i)b^{\dagger}_{j,\uparrow}|\mathrm{G}\rangle
\end{aligned}
\end{equation}
Repetitive application of this identity [Eq.~\eqref{eq:boson-identity}] tells us that $|\alpha\rangle$ can be expanded as a linear combination of $\mathrm{P}_{\mathrm{G}}b^{\dagger}_{i,\uparrow}b^{\dagger}_{j,\uparrow}|\mathrm{G}\rangle$, with $i\ge j$. In the following we will adopt such a real-space basis. To simplify the notation, we define $\gamma=(i,j)$ with $i \ge j$. Correspondingly, we define
\begin{equation}\label{eq:real-basis}
|\gamma\rangle=\mathrm{P}_{\mathrm{G}}b^{\dagger}_{i,\uparrow}b^{\dagger}_{j,\uparrow}|\mathrm{G}\rangle
\end{equation}
We note in passing that the bare spin fluctuation on the RVB ground state takes an extremely simple form in this new basis as
\begin{equation}\label{eq:real-flip}
\begin{aligned}
s^{+}_{\mathbf{q}}|\mathrm{RVB}\rangle&=\sum_{i}e^{i\mathbf{q}\cdot\mathbf{r}_{i}} s^{+}_{i}|\mathrm{RVB}\rangle\\
&=\sum_{i}e^{i\mathbf{q}\cdot\mathbf{r}_{i}} \mathrm{P}_{\mathrm{G}}b^{\dagger}_{i,\uparrow}b_{i,\downarrow}|\mathrm{G}\rangle\\
&=\sqrt{2}\sum_{i,j}e^{i\mathbf{q}\cdot\mathbf{r}_{i}}a(j,i) \mathrm{P}_{\mathrm{G}}b^{\dagger}_{i,\uparrow}b^{\dagger}_{j,\uparrow}|\mathrm{G}\rangle\\
&=\sum_{\gamma}\Phi_{\gamma}(\mathbf{q})|\gamma\rangle
\end{aligned}
\end{equation}
where
\begin{equation}\label{eq:real-source}
\Phi_{\gamma}(\mathbf{q})=\sqrt{2}(e^{i\mathbf{q}\cdot\mathbf{r}_{i_{\gamma}}}-e^{i\mathbf{q}\cdot\mathbf{r}_{j_{\gamma}}})a(j_{\gamma},i_{\gamma})
\end{equation}

In the Ising basis, the basis vector $|\gamma\rangle$ has the following expansion
\begin{equation}\label{eq:ising-basis-amplitude}
|\gamma\rangle=\sum_{R}\psi_{\gamma}(R)|R\rangle
\end{equation}
in which
\begin{equation}\label{eq:reduced-amplitude}
\psi_{\gamma}(R)=\langle R|\gamma\rangle=\langle R_{a}|\mathrm{G}\rangle
\end{equation}
and
\begin{equation}\label{eq:reduced-state}
|R_{a}\rangle=b_{i,\uparrow}b_{j,\uparrow}|R\rangle
\end{equation}
represents, whenever nonvanishing, a configuration containing $NS-1$ bosons of each spin species. The evaluation of $\psi_\gamma(R)$ thus reduces to the computation of the permanent of a $(NS-1)\times(NS-1)$ matrix.

The same basis vector can also be expanded in the valence bond basis. To be specific, let us assume $S=1/2$. We then have
\begin{equation}\label{eq:triplet-expansion}
|\gamma\rangle=\sum_{D}\psi_{D}|i_{\gamma},j_{\gamma},D\rangle
\end{equation}
where $D$ denotes a valence bond configuration with sites $i_{\gamma}$ and $j_{\gamma}$ excluded. These two excluded sites instead both host an up-spin boson in the valence bond basis $|i_{\gamma},j_{\gamma},D\rangle$. Here the expansion coefficient is given by
\begin{equation}\label{eq:triplet-weight}
\psi_{D}=\prod_{k=1}^{NS-1}a(i_{k},j_{k})
\end{equation}

We first compute the Hamiltonian and overlap matrix elements by adopting the Ising basis. This can be done efficiently by sampling the following joint distribution
\begin{equation}\label{eq:importance-weight}
W(R)=\sum_{\gamma}|\psi_{\gamma}(R)|^{2}
\end{equation}
More specifically, introducing the common normalization factor
\begin{equation}\label{eq:normalization}
\mathcal{Z}=\sum_{\gamma}\langle\gamma|\gamma\rangle=\sum_R W(R),
\end{equation}
we have
\begin{equation}\label{eq:ising-hamiltonian}
\begin{aligned}
\frac{\langle\gamma |H|\gamma'\rangle}{\mathcal{Z}}&=\frac{\sum_{R,R'}\psi^{*}_{\gamma}(R)\langle R|H|R'\rangle\psi_{\gamma'}(R')}{\sum_{R}W(R)}\\
&=\frac{\sum_{R}W(R)\frac{\psi^{*}_{\gamma}(R)\sum_{R'}\langle R|H|R'\rangle\psi_{\gamma'}(R')}{W(R)}}{\sum_{R}W(R)}\\
&=\frac{\sum_{R}W(R)V^{*}_{\gamma}(R)V_{\gamma'}(R)E^{\gamma'}_{\mathrm{loc}}(R)}{\sum_{R}W(R)}
\end{aligned}
\end{equation}
Here
\begin{equation}\label{eq:sampling-vector}
V_{\gamma}(R)=\frac{\psi_{\gamma}(R)}{\sqrt{W(R)}}
\end{equation}
is a normalized vector in the space of basis indices.
\begin{equation}\label{eq:excited-local}
E^{\gamma}_{\mathrm{loc}}(R)=\sum_{R'}\langle R|H|R'\rangle\frac{\psi_{\gamma}(R')}{\psi_{\gamma}(R)}
\end{equation}
Similarly, we have
\begin{equation}\label{eq:ising-overlap}
\begin{aligned}
\frac{\langle\gamma |\gamma'\rangle}{\mathcal{Z}}&=\frac{\sum_{R}\psi^{*}_{\gamma}(R)\psi_{\gamma'}(R)}{\sum_{R}W(R)}\\
&=\frac{\sum_{R}W(R)V^{*}_{\gamma}(R)V_{\gamma'}(R)}{\sum_{R}W(R)}
\end{aligned}
\end{equation}
Thus the computations of the Hamiltonian and overlap matrix elements [Eqs.~\eqref{eq:ising-hamiltonian} and~\eqref{eq:ising-overlap}] both reduce to the sampling of the vector $V_{\gamma}(R)$ and are thus highly parallelized. We note that the normalization factor $\mathcal{Z}=\sum_{\gamma}\langle\gamma|\gamma\rangle$ does not affect the eigenvalue problem that we are solving.

The same matrix elements can also be computed by adopting the valence bond basis. More specifically, defining
\begin{equation}\label{eq:vb-joint}
W_{D,D'}=\sum_{\gamma}\psi^{*}_{D}\langle\gamma, D|\gamma, D'\rangle\psi_{D'}
\end{equation}
we have
\begin{equation}\label{eq:vb-hamiltonian}
\begin{aligned}
\frac{\langle\gamma |H|\gamma'\rangle}{\mathcal{Z}}&=\frac{\sum_{D,D'}\psi^{*}_{D}\langle\gamma, D|H|\gamma', D'\rangle\psi_{D'}}{\sum_{D,D'}W_{D,D'}}\\
&=\frac{\sum_{D,D'}W_{D,D'}\frac{\psi^{*}_{D}\langle\gamma, D|H|\gamma', D'\rangle\psi_{D'}}{W_{D,D'}}}{\sum_{D,D'}W_{D,D'}}
\end{aligned}
\end{equation}
Similarly
\begin{equation}\label{eq:vb-overlap}
\begin{aligned}
\frac{\langle\gamma |\gamma'\rangle}{\mathcal{Z}}&=\frac{\sum_{D,D'}\psi^{*}_{D}\langle\gamma, D|\gamma', D'\rangle\psi_{D'}}{\sum_{D,D'}W_{D,D'}}\\
&=\frac{\sum_{D,D'}W_{D,D'}\frac{\psi^{*}_{D}\langle\gamma, D|\gamma', D'\rangle\psi_{D'}}{W_{D,D'}}}{\sum_{D,D'}W_{D,D'}}
\end{aligned}
\end{equation}
On a bipartite lattice, it can be shown that $W_{D,D'}$ is positive definite for any $D$ and $D'$ and can thus be sampled with the Monte Carlo method.

The overlap $\langle\gamma, D |\gamma', D'\rangle$ can be computed by constructing the transition graph of these valence bond configurations. In addition to the closed loops that we encounter in $\langle D | D'\rangle$ in the last subsection, the transition graph now contains two open chains whose endpoints coincide with the positions of the unpaired spinons in the bra and ket states~\cite{Tang}. A site occupied by an unpaired spinon in both configurations is regarded as an open chain of zero length. Since all unpaired spinons carry spin up, each open chain must contain an even number of bonds for the overlap to be nonvanishing. In contrast to a closed loop, which admits two alternating spin configurations, an open chain of even length admits only one such configuration, as the spin orientations at its endpoints are fixed. Consequently, the overlap is given by
\begin{equation}\label{eq:open-chains}
\langle\gamma, D |\gamma', D'\rangle=\begin{cases}
2^{L_{\mathrm{loop}}-(N/2-1)}, & \text{no odd-length chain},\\
0, & \text{otherwise}.
\end{cases}
\end{equation}
Note that there are $\frac{N}{2}-1$ valence bonds in either the bra or the ket state. As before, we assume that all valence bonds are consistently oriented from sublattice $A$ to sublattice $B$. To compute the Hamiltonian matrix element, we note that the Heisenberg term can be rewritten in terms of the permutation operator as
\begin{equation}\label{eq:permutation}
\mathbf{S}_{i}\cdot\mathbf{S}_{j}=\frac{1}{2}P_{i,j}-\frac{1}{4}
\end{equation}
A generalization of the above procedure to cases with larger $S$ is straightforward following the virtual flavor trick. The details can be found in Refs.~\cite{Wierschem,Tang}.

\section{Numerical results}\label{sec:results}
\subsection{General considerations}
We now apply the bosonic RVB theory to several important quantum antiferromagnets. Since the accessible system size is limited by the exponential cost of evaluating matrix permanents in the Ising basis or by the sign problem in loop-gas simulations for frustrated systems, we will focus on unfrustrated systems in this study and adopt the loop-gas algorithm for most of our calculations. For small systems, we also perform independent calculations in the orthonormal Ising basis to check the loop-gas results. The possible application of the theory to frustrated systems will be addressed in the Discussion section.

Here we will focus on two systems. The first system we study is the one-dimensional Heisenberg chain. According to the parity of $2S$, the ground state of the one-dimensional Heisenberg chain oscillates between critical and gapped behavior as a result of the spin Berry phase effect~\cite{Haldane,Haldane2}. The main issue that we want to address here is how the fractionalized excitation in the quantum limit of $S=1/2$ evolves into the coherent magnon excitation in the semiclassical limit of large $S$. Naively, it is not expected that the bosonic RVB theory will provide a satisfactory description of such an evolution. The reason is twofold. First, the standard Schwinger Boson mean-field theory (SBMFT) predicts that the one-dimensional  Heisenberg chain is always gapped no matter the parity of $2S$. More specifically, SBMFT predicts that the spin gap decreases monotonically with the value of $S$. Clearly, SBMFT fails to capture the Berry phase effect that distinguishes integer-spin chains from half-integer-spin chains. Second, SBMFT predicts that the spin fluctuation spectrum of the one-dimensional Heisenberg chain is made up entirely of the incoherent two-spinon continuum. While spectral weight becomes increasingly concentrated near the lower edge of the continuum with the increase of $S$, coherent magnon modes never emerge for any value of $S$. As we show below, enforcing the local boson occupancy constraint through Gutzwiller projection remedies both shortcomings of SBMFT. The resulting variational theory accurately describes both the ground-state properties and the spin dynamics of the one-dimensional Heisenberg chain for arbitrary spin $S$.

The second system that we study is the spin-$1/2$ Heisenberg antiferromagnet defined on the square lattice (SQAFH) as a preliminary application of the theory to two-dimensional quantum antiferromagnets. It is well known that the SBMFT predicts the same form of magnon dispersion as that of the linear spin-wave theory (LSWT) for this model. It also captures the leading renormalization of the magnon energies due to spin-wave interactions, as given by the Oguchi factor~\cite{Oguchi}. However, it fails to describe the anomalous behavior of the spin fluctuation spectrum around the $X=(\pi,0)$ point. More specifically, it fails to reproduce the roton-like minimum in the magnon dispersion, the suppression of coherent magnon weight and the related emergence of large incoherent spectral weight above the magnon energy around the $X$ point~\cite{Piazza,Shao}. Although our calculations are limited to modest system sizes and should be extended to larger lattices, these preliminary results already show unequivocally that enforcing the local boson occupancy constraint through Gutzwiller projection remedies all three shortcomings of SBMFT near the $X$ point.

\subsection{The one-dimensional antiferromagnetic Heisenberg spin chains}\label{sec:chains}
\subsubsection{General results}
 In the SBMFT description, we introduce the following RVB order parameter between nearest neighboring sites on the spin chain
 \begin{equation}\label{eq:chain-ansatz}
A=\langle \hat{A}_{i,i+1}\rangle
\end{equation}
 which is assumed to be real and uniform. With this ansatz, the mean-field Hamiltonian of the one-dimensional antiferromagnetic Heisenberg spin chain takes the form
 \begin{equation}\label{eq:chain-mf}
H_{\mathrm{MF}}=-JA\sum_{i}(\hat{A}_{i,i+1}+\hat{A}^{\dagger}_{i,i+1})+\lambda\sum_{i,\alpha}b^{\dagger}_{i,\alpha}b_{i,\alpha}
\end{equation}
A Fourier transform followed by a Bogoliubov transformation brings $H_{\mathrm{MF}}$ into the diagonal form
 \begin{equation}\label{eq:chain-diagonal}
H_{\mathrm{MF}}=\sum_{k,\alpha}E_{k}\beta^{\dagger}_{k,\alpha}\beta_{k,\alpha}+C
\end{equation}
 where
 \begin{equation}\label{eq:spinon-dispersion}
E_{k}=\sqrt{\lambda^{2}-2(JA\sin k)^{2}}
\end{equation}
 is the mean-field dispersion of the spinon created by $\beta^{\dagger}_{k,\alpha}$. $C$ is an unimportant constant.

\begin{figure}[!htb]
\centering
\includegraphics[width=0.95\linewidth]{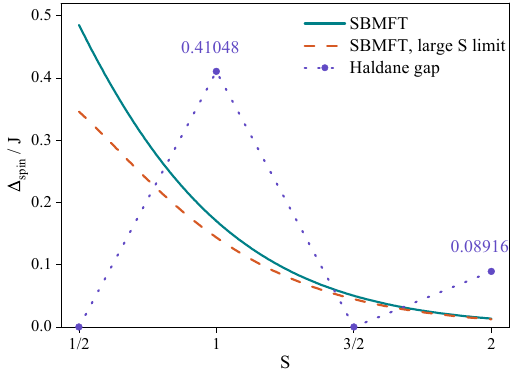}
\caption{The evolution of the spin gap of the one-dimensional antiferromagnetic Heisenberg chain as predicted by the SBMFT. The dashed line illustrates the large-$S$ limit behavior of the mean field gap. A list of the best-known estimate for the Haldane gap is given in Table~\ref{tab:1d_summary}.}
\label{fig:mf-gap}
\end{figure}

 The self-consistent equation for the RVB order parameter $A$ and the spinon number equation are given by
\begin{equation}\label{eq:chain-saddle}
\begin{aligned}
A&=\frac{1}{N}\sum_{k}\frac{JA\sin^{2}k}{E_{k}}\\
2S&=\frac{1}{N}\sum_{k}(\frac{\lambda}{E_{k}}-1)
\end{aligned}
\end{equation}
Solving the coupled equations in Eq.~\eqref{eq:chain-saddle}, we find that the mean-field ground state is gapped for any $S$. More specifically, the spin gap vanishes exponentially in the large-$S$ limit as
\begin{equation}\label{eq:mf-gap}
\Delta^{\mathrm{MF}}_{\mathrm{spin}}=2\sqrt{\lambda^2-2J^2A^2}\simeq16JSe^{-\pi(S+1/2)}
\end{equation}
An illustration of the evolution of the spin gap is shown in Fig.~\ref{fig:mf-gap}. The SBMFT predicts erroneously a nonzero spin gap for half-odd-integer-spin Heisenberg chains. The value of the spin gap for the integer-spin Heisenberg chain is, on the other hand, underestimated by the SBMFT.

The mean-field ground state takes the form of a coherent state of spinon pairs
\begin{equation}\label{eq:chain-pairs}
|\mathrm{G}\rangle=\exp\left(\sum_{i,j}a(i-j)\hat{A}^{\dagger}_{i,j}\right)|0\rangle
\end{equation}
Here the RVB amplitude $a(i-j)$ is given by
\begin{equation}\label{eq:bond-amplitude}
a(i-j)=\frac{iAJ}{N}\sum_{k}\frac{\sin k}{\lambda+E_{k}}e^{ik(i-j)}
\end{equation}
We note that $a(i-j)$ is nonzero only when $i$ and $j$ belong to the opposite sublattices and is anti-symmetric under the exchange of $i$ and $j$, i.e., $a(i-j)=-a(j-i)$. More specifically, $a(i-j)$ is positive for any pair of sites $i$ and $j$ with $i\in A$ and $j\in B$. The RVB amplitude becomes progressively longer ranged with the increase of $S$.

We now turn to the Gutzwiller-projected RVB state, which is obtained by applying the Gutzwiller projector $\mathrm{P}_{\mathrm{G}}$ to the mean-field ground state. Up to an overall normalization factor, we have
\begin{equation}\label{eq:chain-projection}
|\mathrm{RVB}\rangle=\mathrm{P}_{\mathrm{G}}|\mathrm{G}\rangle=\mathrm{P}_{\mathrm{G}}\left(\sum_{i,j}a(i-j)\hat{A}^{\dagger}_{i,j}\right)^{NS}|0\rangle
\end{equation}
The sign structure of the $a(i-j)$ ensures that the projected state $|\mathrm{RVB}\rangle$ obeys the Marshall sign rule~\cite{Marshall}
\begin{equation}\label{eq:marshall}
\operatorname{Sgn}[\psi(R)]=(-1)^{\sum_{i\in A}(S-m_{i})}
\end{equation}
Here, $m_{i}$ denotes the value of $S^{z}_{i}$ in the Ising configuration $R$.

In practice, we find the mean-field form of the RVB amplitude as determined from Eq.~\eqref{eq:bond-amplitude} is somewhat too restrictive to capture the structure of the ground state accurately. For this reason, we will treat the RVB amplitudes $a(i-j)$ directly as variational parameters and determine their optimal values by minimizing the variational energy. In doing so, we retain the translational invariance and bipartite structure of the RVB amplitudes. To ensure that the projected state obeys the Marshall sign rule, we further require that $a(i-j)>0$ for all pairs of sites with $i\in A$ and $j\in B$. Thus, for a periodic chain of $N$ sites with $N$ a multiple of four, we have $N/4$ positive real variational parameters, one for each distinct odd bond length. These RVB amplitudes can be readily optimized using either the stochastic reconfiguration (SR) method~\cite{SR,YunokiSorella} or the recently developed finite-depth BFGS method~\cite{YangFD,Nocedal}.

We have performed the ground-state optimization and the GRPA calculation on an $L=256$ chain with periodic boundary conditions. We have accumulated over $10^{8}$ samples in our loop-gas sampling of the Gutzwiller-projected RVB state.

\subsubsection{\texorpdfstring{$S=1$}{S = 1} Heisenberg chain}\label{sec:spin-one}
We start our discussion with the particularly striking case of the spin-1 Heisenberg antiferromagnetic chain. The ground state of the system, while quantum disordered, exhibits a series of novel properties. In particular, it is a paradigmatic example of a symmetry-protected topological (SPT) phase~\cite{Haldane,Pollmann}. One nontrivial consequence of this topological character is the emergence of an effectively free spin-$1/2$ degree of freedom at each end of an open chain~\cite{AKLT,WhiteHuse}. In addition, the ground state exhibits hidden string order~\cite{denNijs}. The excitation spectrum is equally remarkable, featuring both a coherent magnon mode and a continuum of excitations~\cite{WhiteAffleck}.

This model has been extensively studied using a variety of numerical methods, including quantum Monte Carlo simulations~\cite{Todo} and the density matrix renormalization group (DMRG) method~\cite{WhiteHuse}. It has also been investigated within a fermionic RVB framework based on a three-flavor slave-fermion representation~\cite{LiuGround,LiuExc}. As we will see below, SBMFT fails to capture most of the properties of this model, either quantitatively or qualitatively. By contrast, applying the Gutzwiller projection to both the mean-field ground state and the corresponding excited states yields a remarkably accurate description of both the ground-state properties and the spin dynamics of this model.

For $S=1$, solving the self-consistent equations [Eq.~\eqref{eq:chain-saddle}] yields
\begin{equation}\label{eq:s1-saddle}
A\simeq1.671017,\qquad \lambda\simeq 2.364705J
\end{equation}
The ground energy per site evaluated in the mean-field ground state $|\mathrm{G}\rangle$ is
\begin{equation}\label{eq:s1-mf-energy}
\varepsilon^{\rm MF}=J\langle\mathbf S_i\cdot\mathbf S_{i+1}\rangle_{\rm MF}=-3JA^2/4\simeq -2.094222J
\end{equation}
This is approximately $3/2$ times that of the best-known estimate from DMRG simulation~\cite{WhiteHuse}, which is
\begin{equation}\label{eq:s1-ref-energy}
\varepsilon^{\mathrm{ref}}\simeq -1.40148404J
\end{equation}
The spinon dispersion has minima at $k=\pm \frac{\pi}{2}$, with a spinon gap of $\Delta_{s}\simeq 0.08507J$. The spin fluctuation spectrum, obtained by convolving two single-spinon spectra, reaches its lowest energy at $q=\pi$, with a corresponding spin gap of
\begin{equation}\label{eq:s1-mf-gap}
\Delta^{\mathrm{SBMFT}}_{\mathrm{spin}}=2\Delta_{s}\simeq 0.170147J
\end{equation}
This is only about $41\%$ of the known best estimate from DMRG and QMC simulations~\cite{WhiteHuse,Todo}, which is
\begin{equation}\label{eq:s1-ref-gap}
\Delta^{\mathrm{ref}}_{\mathrm{spin}}\simeq 0.41048J
\end{equation}
Beyond this substantial underestimation of the spin gap, SBMFT suffers from a more fundamental limitation. As we will see below, it fails to account for the emergence of a coherent magnon mode below the two-spinon continuum.

We now turn to the Gutzwiller-projected RVB state with the optimized RVB amplitudes. The resulting ground-state energy per site is
\begin{equation}\label{eq:s1-energy}
\varepsilon^{\mathrm{GP}}\simeq-1.400754(13)J
\end{equation}
Parentheses on our Monte Carlo estimates give one standard error in the last quoted digits. We hold the optimized variational parameters fixed when estimating these errors. They do not include uncertainty in the optimization or in the reference energies. The above value is in excellent agreement with the best available DMRG estimate, $\varepsilon^{\mathrm{ref}}$. The relative error in the variational ground-state energy is only
\begin{equation}\label{eq:relative-error}
r=\left|\frac{\Delta\varepsilon}{\varepsilon^{\mathrm{ref}}}\right|\simeq0.05211(90)\%
\end{equation}
Here $\Delta\varepsilon=\varepsilon^{\mathrm{GP}}-\varepsilon^{\mathrm{ref}}$.
We have also computed the variance of the energy in the optimized variational ground state as defined by
\begin{equation}\label{eq:variance}
\sigma^{2}=\frac{1}{L}(\langle H^{2}\rangle-|\langle H\rangle|^{2})
\end{equation}
We find that $\sigma^{2}$ is as small as $3.29(33)\times 10^{-3}J^{2}$ for $L=256$. Together with the small relative error in the ground-state energy, this result suggests that the optimized variational ground state is a remarkably good approximation to the exact ground state of the system. In fact, given the values of $\Delta\varepsilon$ and $\sigma^{2}$ we can obtain the upper bound on the squared overlap between the optimized RVB state and the exact ground state. Denoting the true ground state of the system as $|\mathrm{GS}\rangle$, it is easy to find that
\begin{equation}\label{eq:overlap-bound}
P_{0}(L)=|\langle\mathrm{RVB}|\mathrm{GS}\rangle|_{L}^{2}\le\frac{\sigma^{2}}{L(\Delta\varepsilon)^{2}+\sigma^{2}}
\end{equation}
Substituting the values of $\Delta\varepsilon$ and $\sigma^{2}$ obtained above into Eq.~\eqref{eq:overlap-bound}, we find
\begin{equation}\label{eq:s1-bound}
P_{0}(L=256)\lesssim 96.02(38)\%
\end{equation}
To assess how closely this upper bound is approached for the $L=256$ chain, we have computed the squared overlap for a smaller chain with $L=16$ sites by exactly diagonalizing the Hamiltonian. We find that $P_{0}(L=16)$ is as high as $99.7\%$. As a rough extrapolation, we approximate both the exact and variational ground states of the $L=256$ chain by tensor products of their respective counterparts on 16 independent chains of $L=16$ sites each. Under this approximation, we obtain
\begin{equation}\label{eq:s1-product}
P_0(L=256)\simeq [P_0(L=16)]^{16}\simeq 95.3\%.
\end{equation}
This estimate is surprisingly close to the upper bound given by Eq.~\eqref{eq:s1-bound}, suggesting that the bound may be nearly saturated and thus provide a good estimate of the actual squared overlap for the $L=256$ chain. To check this inference, we fitted the squared overlaps obtained by exact diagonalization for chain lengths $8 \leq L \leq 16$ to the exponential form
\begin{equation}\label{eq:scaling}
P_0(L)=\exp\!\left(-\frac{L}{\xi}\right).
\end{equation}
Extrapolating to $L=256$ with the fitted value of $\xi$ gives
\begin{equation}\label{eq:s1-extrapolation}
P_0(256)\simeq (96.0\pm 0.4)\%.
\end{equation}
This extrapolation provides further evidence that the 256-site chain nearly saturates the bound in Eq.~\eqref{eq:s1-bound}.

\begin{figure}[!htb]
\centering
\includegraphics[width=0.96\linewidth]{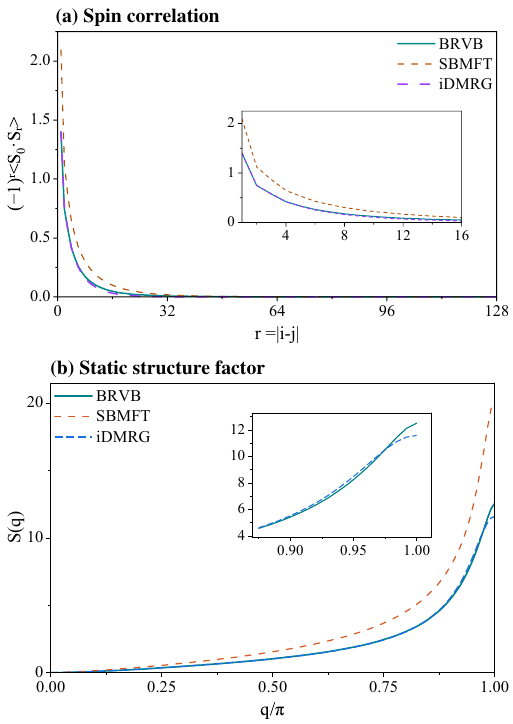}
\caption{Comparison of (a) the staggered spin correlation function $(-1)^r\langle\mathbf S_0\cdot\mathbf S_r\rangle$ and (b) the static spin structure factor $S(q)$ for the $S=1$ chain. We note that both the results of the Gutzwiller-projected bosonic RVB state (BRVB) and SBMFT are obtained on a $L=256$ chain with periodic boundary conditions. The iDMRG results applies otherwise to an infinite chain.}
\label{fig:s1-static}
\end{figure}

Besides the ground-state energy, which reduces to the correlation between nearest neighboring spins, the Bosonic RVB theory also accurately captures spin correlations at larger separations. Shown in Fig.~\ref{fig:s1-static}(a) is the comparison of the spin correlation evaluated from the Bosonic RVB theory and that estimated from DMRG simulation. The corresponding comparison between the static spin structure factors is shown in Fig.~\ref{fig:s1-static}(b). The two methods agree well for both quantities. Comparison with the unprojected SBMFT results shows that Gutzwiller projection substantially improves the agreement with DMRG in both real and momentum space.

\begin{figure}[!htb]
\centering
\includegraphics[width=0.94\linewidth]{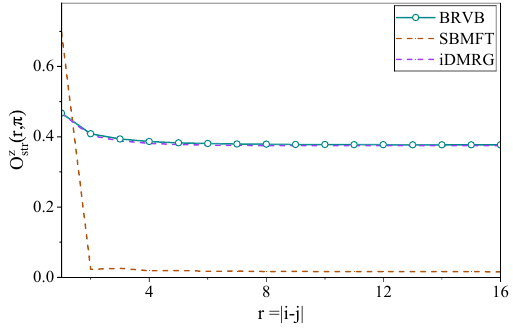}
\caption{String correlation [Eq.~\eqref{eq:string-one}] in the $S=1$ Heisenberg chain at short distances. BRVB and SBMFT results are obtained on a periodic chain of $L=256$ sites. The iDMRG result is for an infinite chain.}
\label{fig:s1-string}
\end{figure}

\begin{figure*}[!t]
\centering
\includegraphics[width=1\linewidth]{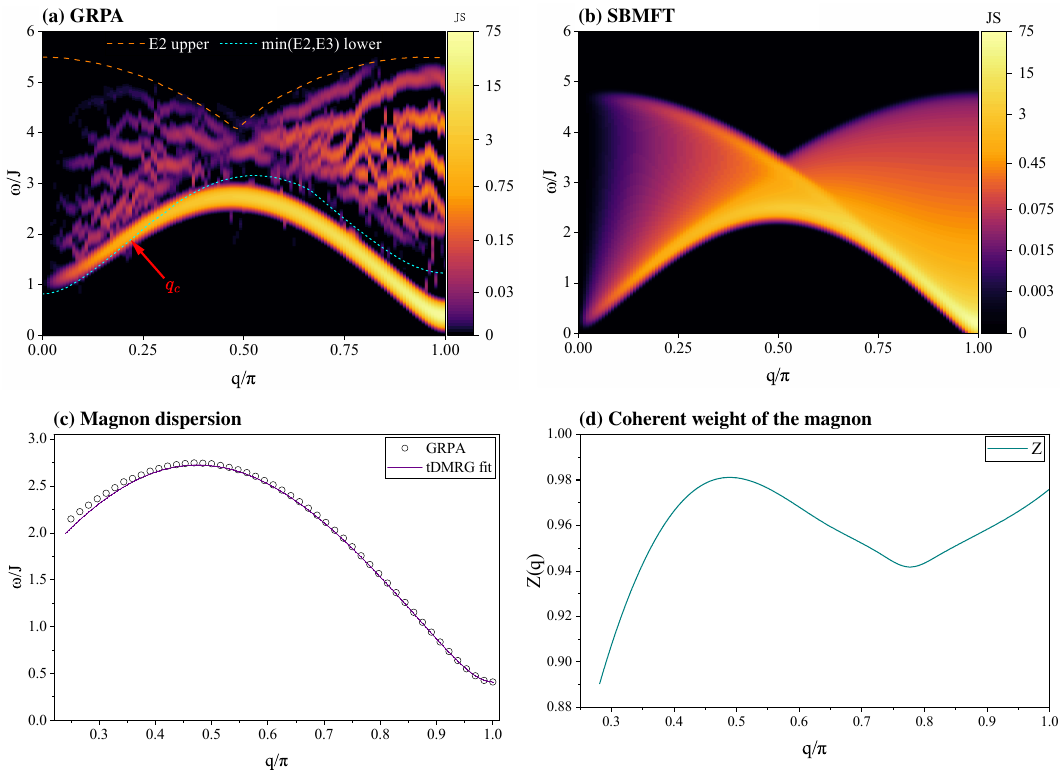}
\caption{Comparison of the spin fluctuation spectra of the $S=1$ Heisenberg chain from (a) GRPA and (b) SBMFT on a periodic chain of $L=256$ sites, with Gaussian broadening $\sigma_\omega=0.08J$. In (a), the cyan dotted line marks the lower of the two-magnon and three-magnon thresholds at each momentum. The orange dashed line marks the upper edge of the two-magnon continuum. The magnon branch meets the continuum at $q_c$ and persists as a sharp resonance within it for $q<q_c$. To construct the continuum boundaries, we use the lower edge of the spectrum in place of the single-magnon energy for momenta below $q_c$. (c) Magnon dispersion compared with the t-DMRG fit~\cite{WhiteAffleck}. (d) Quasiparticle weight $Z(q)$.}
\label{fig:s1-dynamics}
\end{figure*}

The ground state of the \(S=1\) antiferromagnetic Heisenberg chain exhibits a hidden form of long-range antiferromagnetic order known as string order~\cite{denNijs}. This hallmark of the Haldane phase is revealed by the nonlocal string correlation function
\begin{equation}\label{eq:string-one}
\mathcal{O}^{z}_{\mathrm{string}}(r)=-\left\langle S^{z}_{i}\exp\left( i\pi\sum^{i+r-1}_{l=i+1}S^{z}_{l}\right) S^{z}_{i+r} \right\rangle
\end{equation}
which approaches a nonzero value as $r\to\infty$. In the spin-$1$ AKLT model, which lies in the same symmetry-protected topological phase as the $S=1$ Heisenberg chain, this order follows directly from the exact matrix product representation of the ground state~\cite{AKLT,Pollmann}. As shown in Fig.~\ref{fig:s1-string}, the Gutzwiller-projected Bosonic RVB state accurately reproduces the string correlations obtained from DMRG simulation and captures the long-range string order missed by unprojected SBMFT. Averaging the string correlation over $96\leq r\leq128$ on the $L=256$ chain gives $0.37658(12)$ for the projected state, $0.603(33)\%$ above the DMRG estimate of $0.374325$~\cite{WhiteHuse}.

Having established that the Gutzwiller-projected Bosonic RVB state accurately captures the ground-state properties of the $S=1$ Heisenberg chain, we now use it as the starting point for our GRPA calculation of the spin dynamics. The spin fluctuation spectrum as computed from our GRPA theory is shown in Fig.~\ref{fig:s1-dynamics}(a) and is compared with the prediction of SBMFT [Fig.~\ref{fig:s1-dynamics}(b)]. The most important difference in the predictions from both theories is the emergence of a coherent magnon mode below the threshold of the spectral continuum in the GRPA theory, which is totally missed by the SBMFT. The dispersion of the magnon mode as computed from the GRPA theory is found to agree extremely well with the result from t-DMRG simulation~\cite{WhiteAffleck}, as is illustrated in Fig.~\ref{fig:s1-dynamics}(c). In particular, the GRPA predicts a spin gap of $\Delta_{\mathrm{spin}}\simeq 0.4092(23)J$, consistent with the t-DMRG estimate of $0.4105J$. We estimated the standard error of the dominant pole at $q=\pi$ from 512 bootstrap samples of the 128 independent Monte Carlo chains.

We note that the magnon dispersion has also been studied from the fermionic RVB perspective in Ref.~\cite{LiuExc}, in which the authors have introduced a fermionic slave particle with three flavors to accommodate the three components of the $S=1$ spin. Although the fermionic RVB theory captures the overall shape of the magnon dispersion, our bosonic RVB theory achieves substantially better quantitative agreement with the t-DMRG results. For example, the fermionic RVB theory predicts a spin gap of $\Delta_{\mathrm{spin}}=(0.44\pm0.04)J$, whose central value exceeds the t-DMRG estimate by approximately $7.2\%$. A further advantage of bosonic RVB theory is that it provides a unified description of antiferromagnetic Heisenberg chains with arbitrary spin $S$. As we will see below, the accuracy of the theory improves with increasing $S$.

The magnon mode is found to disperse across the two-magnon threshold at $q_{c}\simeq 0.24\pi$, below which it dives into the continuum and becomes a rather sharp resonance. Such a behavior again agrees very well with the findings of t-DMRG simulation~\cite{WhiteAffleck}. We find that the magnon mode contains a large portion of the total spectral weight. Plotted in Fig.~\ref{fig:s1-dynamics}(d) is the quasiparticle weight $Z(q)$, namely the ratio between the spectral weight contained in the coherent magnon mode and the total spin fluctuation weight $S(q)$. The momentum dependence of $Z(q)$ is found to be non-monotonic. This can be attributed to the non-monotonic momentum dependence of the separation between the magnon mode and the continuum threshold.

We note that SBMFT fails to reproduce the correct spin fluctuation spectrum even if we include the RPA correction in the spin channel. In fact, the mean-field decoupling in the RVB channel already captures the dominant effect of the Heisenberg exchange. Using the full exchange again in the spin channel would therefore cause a double-counting problem. Indeed, the ground state of SBMFT is extremely susceptible to such an RPA correction. More specifically, suppose we correct the bare spin susceptibility $\chi_{0}(q,\omega)$ as computed from SBMFT by the following RPA correction
\begin{equation}\label{eq:rpa}
\chi(q,\omega)=\frac{\chi_{0}(q,\omega)}{1-gJ(q)\chi_{0}(q,\omega)}
\end{equation}
in which $J(q)=2J\cos q$ is the Fourier transform of the Heisenberg exchange coupling and $g$ is a renormalization factor that sets the strength of the residual exchange. One finds that the static magnetic susceptibility at $q=\pi$ would diverge at a residual exchange as small as $g_{c}J\simeq 0.009J$. More importantly, the introduction of such an RPA correction would further suppress the already underestimated mean-field spin gap $\Delta^{\mathrm{SBMFT}}_{\mathrm{spin}}$ and thus enhance the discrepancy with the t-DMRG value of $0.4105J$.

Besides the dispersion of the coherent magnon mode, the GRPA theory also captures the approximate energy range of the spectral continuum, although statistical uncertainties and finite-size effects are larger for the continuum than for the coherent magnon mode. In particular, the spectral continuum as predicted by the GRPA theory is roughly bounded from below by the lower of the two-magnon and the three-magnon thresholds. Most of the continuum weight lies below the upper edge of the two-magnon continuum. This agrees qualitatively with the findings from the t-DMRG simulation~\cite{WhiteAffleck}. For example, t-DMRG simulation predicts that the spectral continuum at $q=\pi$ starts from $3\Delta_{\mathrm{spin}}\simeq1.23J$, namely the threshold of the three-magnon continuum, and ends around $13\Delta_{\mathrm{spin}}\simeq5.33J$, which is just the upper edge of the two-magnon continuum.

We note that the projected basis $|\alpha\rangle=\mathrm{P}_{\mathrm{G}}\beta^{\dagger}_{m,\uparrow}\beta^{\dagger}_{n,\uparrow}|\mathrm{G}\rangle$ that we have adopted here is constructed to describe the excitation of a pair of spinons. However, a comparison of the GRPA result with the spin fluctuation spectrum predicted by SBMFT indicates that the multi-magnon continuum spans nearly the same energy range as the two-spinon continuum in SBMFT. This makes it difficult to judge if the spectral continuum should be attributed to spinon excitation or multi-magnon excitation. In our view, unless we can resolve sharper spectral features within the continuum that distinguish between these two scenarios, the choice between a spinon and a multi-magnon interpretation of the continuum remains largely a matter of convenience.

We also note that the detailed spectral weight distribution within the continuum obtained from our GRPA calculations is subject to considerable uncertainty. This uncertainty arises from the limited sampling statistics, finite-size effects, and the restricted dimensionality of the variational subspace. Given our limited computational resources, we were able to sample at most $10^{9}$ loop-gas configurations in our Monte Carlo simulations. Moreover, even for the longest chain we simulated $(L=256)$, the variational subspace contains only 64 basis vectors, whose norms vary considerably. Resolving the fine structure of the spectral continuum will therefore require both increasing the Monte Carlo sample size and extending the variational basis beyond the two-spinon sector to include higher-order multi-spinon excitations. In the Discussion section, we will return to this issue and propose a possible scheme for truncating the enlarged variational basis.

\subsubsection{\texorpdfstring{$S=2$}{S = 2} Heisenberg chain}\label{sec:spin-two}
We now apply the bosonic RVB theory to the $S=2$ antiferromagnetic Heisenberg chain. We begin with the SBMFT results. Solving the self-consistent equation gives
\begin{equation}\label{eq:s2-saddle}
A\simeq 3.085375, \  \ \lambda\simeq 4.363385J
\end{equation}
The mean-field ground-state energy per site is
\begin{equation}\label{eq:s2-mf-energy}
\varepsilon^{\mathrm{MF}}\simeq -7.139656J
\end{equation}
As in the $S=1$ chain, the magnitude of the mean-field energy is approximately $3/2$ times that of the benchmark energy, $\varepsilon^{\mathrm{ref}}\simeq -4.7612J$~\cite{Scholl}. The mean-field spin gap is given by
\begin{equation}\label{eq:s2-mf-gap}
\Delta_{\mathrm{spin}}\simeq0.013551J
\end{equation}
which is only about $15\%$ of the benchmark value, $\Delta_{\mathrm{spin}}^{\mathrm{ref}}\simeq 0.089J$~\cite{Todo,Ueda}.

The ground-state energy per site obtained by optimizing the Gutzwiller-projected RVB state is
\begin{equation}\label{eq:s2-energy}
\varepsilon^{\mathrm{GP}}\simeq-4.760754(13)J
\end{equation}
This is extremely close to the best-known estimate obtained from DMRG simulation~\cite{Scholl}, which is
\begin{equation}\label{eq:s2-ref-energy}
\varepsilon^{\mathrm{ref}}\simeq-4.761248J
\end{equation}
corresponding to a relative error of $r\simeq0.01037(27)\%$. The optimized state also has a small energy variance,
\begin{equation}\label{eq:s2-variance}
\sigma^{2}\simeq3.64(33)\times10^{-3}J^{2}
\end{equation}
For the 256-site chain, the estimated upper bound on the squared overlap $P_0$ [Eq.~\eqref{eq:overlap-bound}] between the optimized RVB state and the exact ground state is
\begin{equation}\label{eq:s2-bound}
P_{0}(L=256)\lesssim 98.32(18)\%
\end{equation}
Indeed, a direct calculation for the 16-site chain gives $P_{0}(16)\simeq99.92\%$, implying that $P_{0}(L=256)\simeq[P_{0}(16)]^{16}\simeq98.8\%$. An extrapolation of $P_{0}(L)$ obtained for $L\in[8,16]$ assuming the exponential size dependence $P_0(L)=\exp(-L/\xi)$ predicts that  $P_{0}(256)\simeq98.3\%$. The above upper bound is thus almost saturated.

\begin{figure*}[!t]
\centering
\includegraphics[width=1\linewidth]{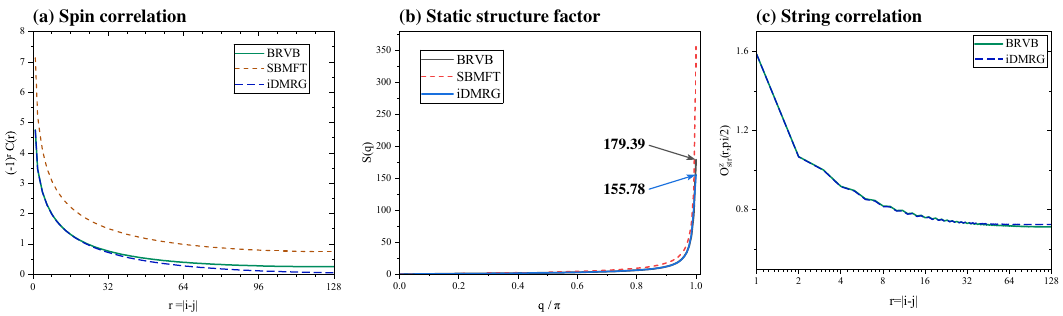}
\caption{Static correlations in the $S=2$ Heisenberg chain. (a) Staggered spin correlation function. (b) Static spin structure factor. (c) String correlation at a twist angle of $\pi/2$ [Eq.~\eqref{eq:string-two}]. BRVB and SBMFT results are obtained on a periodic chain of $L=256$ sites. The iDMRG results are for an infinite chain.}
\label{fig:s2-static}
\end{figure*}

\begin{figure}[!htb]
\centering
\includegraphics[width=0.98\linewidth]{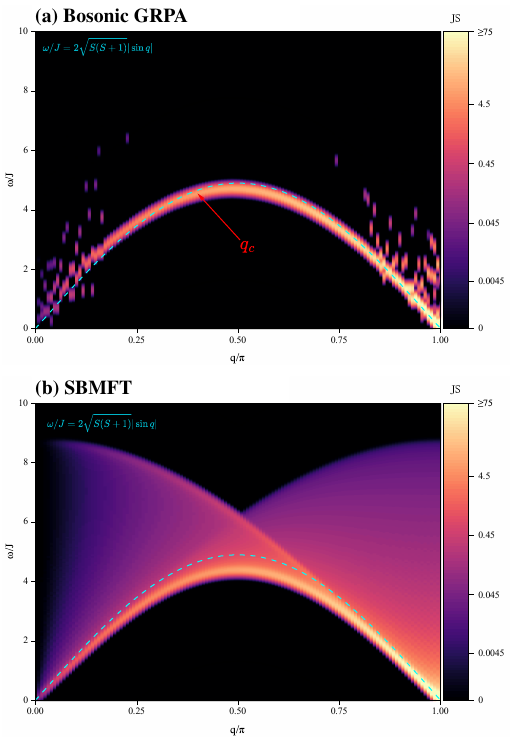}
\caption{Comparison of the spin fluctuation spectrum as computed from (a) the GRPA theory and (b) SBMFT for the $S=2$ antiferromagnetic Heisenberg chain with $L=256$ sites. The Gaussian broadening is $\sigma_\omega=0.08J$. The dashed curves illustrates the dispersion predicted by the LSWT Eq.~\eqref{eq:spin-wave}.}
\label{fig:s2-dynamics}
\end{figure}

Besides the ground-state energy, the spin correlation in the ground state is also accurately reproduced by the Gutzwiller-projected RVB state. Shown in Fig.~\ref{fig:s2-static}(a,b) is the comparison of the spin correlation function and the static spin structure factor with the results obtained from DMRG simulation. In addition, we have also computed the string correlation function with a twist angle of $\frac{\pi}{2}$~\cite{Scholl} in $|\mathrm{RVB}\rangle$ [Fig.~\ref{fig:s2-static}(c)]. The generalized string correlation is defined as follows
\begin{equation}\label{eq:string-two}
\mathcal{O}^{z}_{\mathrm{string}}(r)=-\left\langle S^{z}_{i}\exp\left(i\frac{\pi}{2}\sum_{i<l<i+r}S^{z}_{l}\right)S^{z}_{i+r}\right\rangle
\end{equation}
 The agreement with the DMRG results for both of these correlations is remarkable. If we compare these results with those obtained on the $S=1$ chain, we find that the accuracy of Bosonic RVB theory improves with the increase of the spin length $S$. We therefore expect the theory to yield even more accurate results for Heisenberg chains with larger integer values of $S$.
 We then apply the GRPA theory to compute the spin fluctuation spectrum of the $S=2$ Heisenberg chain on the optimized RVB state. We note that the computational cost of simulating the Bosonic RVB state increases with $S$. Given our limited computational resources, we were able to sample at most $10^{9}$ loop-gas configurations in our Monte Carlo simulations. Consequently, the resulting dynamical spin structure factor is subject to larger statistical uncertainties than its counterpart for $S=1$. Figure~\ref{fig:s2-dynamics} compares the GRPA spectrum with the prediction of SBMFT. The $S=2$ spectrum closely resembles the $S=1$ spectrum in its overall shape, with both featuring a coherent magnon mode and a continuum of excitations. Fitting the GRPA magnon dispersion near $q=\pi$ to a relativistic form yields a spin gap of
\begin{equation}\label{eq:s2-gap}
\Delta_{\mathrm{spin}}\simeq0.087J
\end{equation}
which is close to both the QMC estimate of $0.08917(4)J$~\cite{Todo} and the DMRG estimate of $0.0891623(9)J$~\cite{Ueda}. The coherent magnon mode carries a substantial fraction of the total spectral weight of the spin fluctuations. At $q=\pi$, for example, the quasiparticle weight is as high as $Z_{q=\pi}\simeq0.9837$. The spectral weight carried by the continuum is considerably smaller than that predicted by SBMFT.

We note that, apart from the small spin gap at $q=\pi$, the magnon dispersion of the $S=2$ Heisenberg chain already closely follows the momentum dependence predicted by the linear spin-wave theory (LSWT). Taking the spin length to be $\sqrt{S(S+1)}$, we obtain
\begin{equation}\label{eq:spin-wave}
E_{q}=2J\sqrt{S(S+1)}|\sin q|
\end{equation}
This close agreement suggests that the $S=2$ Heisenberg chain is already quite close to the large-$S$ limit, in which LSWT becomes exact. In this limit, the two-magnon threshold approaches the single-magnon dispersion. In particular, for the magnon dispersion given by Eq.~\eqref{eq:spin-wave}, the two-magnon threshold coincides exactly with the single-magnon energy at every momentum $q$. This follows from the inequality
\begin{equation}\label{eq:triangle-inequality}
\begin{aligned}
E_{q-q'}+E_{q'}&=2J\sqrt{S(S+1)}\left[|\sin (q-q')|+|\sin q'|\right]\\
&\ge  2J\sqrt{S(S+1)} |\sin q|
\end{aligned}
\end{equation}
Here equality holds whenever either magnon carries momentum $0$ or $\pi$. From Fig.~\ref{fig:s2-dynamics}(a) and Eqs.~\eqref{eq:spin-wave} and~\eqref{eq:triangle-inequality} it is clear that the two-magnon threshold for the $S=2$ Heisenberg chain is already very close to the magnon dispersion everywhere in the Brillouin zone. In determining the two-magnon threshold from the GRPA spectrum, we again use the lower edge of the spectrum as a proxy for the single-magnon energy for $q<q_{c}$, where the magnon mode merges into the continuum and becomes a resonance. From the intersection of the magnon dispersion with the two-magnon threshold thus obtained, we estimate the critical momentum to be $q_{c}\simeq 0.4\pi$. For $q>q_{c}$, the magnon mode remains coherent, whereas for $q<q_{c}$, it evolves into a relatively sharp resonance within the two-magnon continuum.

Limited sampling statistics, finite-size effects, and the restricted dimensionality of the variational subspace prevent us from resolving the fine structure of the weak spectral continuum. Resolving these spectral features will require more extensive calculations, which we leave for future work.

\subsubsection{\texorpdfstring{Half-odd-integer-$S$}{Half-odd-integer-S} Heisenberg chains}\label{sec:half-odd}
Half-odd-integer-$S$ Heisenberg  chains pose a serious challenge for bosonic RVB theory because its mean-field starting point, SBMFT, predicts a finite spin gap regardless of the parity of $2S$. On the other hand, it is well known from the Lieb-Schultz-Mattis theorem~\cite{LSM,Affleck} that all half-odd-integer-$S$ Heisenberg chains should be gapless. From the effective field theory perspective, half-odd-integer-$S$ Heisenberg chains are again argued to be gapless as a result of the destructive interference effect of the topological term in their low-energy effective action~\cite{Haldane,Haldane2}. Remarkably, as we will show below, the fundamental distinction between integer and half-odd-integer spins, lost at the mean-field level, reemerges upon enforcing the local boson occupancy constraint through Gutzwiller projection. We find that the Gutzwiller-projected bosonic RVB state and the GRPA built upon it provide a remarkably accurate description of both the ground-state properties and the spin dynamics of half-odd-integer-$S$ Heisenberg chains.

We begin with the $S=1/2$ Heisenberg chain, which represents the extreme quantum limit. The solution of the self-consistent equation yields $A\simeq 0.96059$ and $\lambda\simeq 1.379962J$. The mean-field ground-state energy per site is $\varepsilon^{\mathrm{MF}}\simeq -0.692050J$. This value is significantly lower than the exact result of $\varepsilon^{\mathrm{ref}}=(-\ln 2+\frac{1}{4})J\simeq-0.4431J$~\cite{Hulthen} even if we take into account the reduction factor of $3/2$. More importantly, the SBMFT also predicts erroneously a substantial spin gap of $\Delta^{\mathrm{MF}}_{\mathrm{spin}}\simeq0.485093J$ for this gapless system. These discrepancies make the $S=\frac{1}{2}$ Heisenberg chain a particularly stringent test of Gutzwiller-projected bosonic RVB theory.

\begin{figure}[!htb]
\centering
\includegraphics[width=0.97\linewidth]{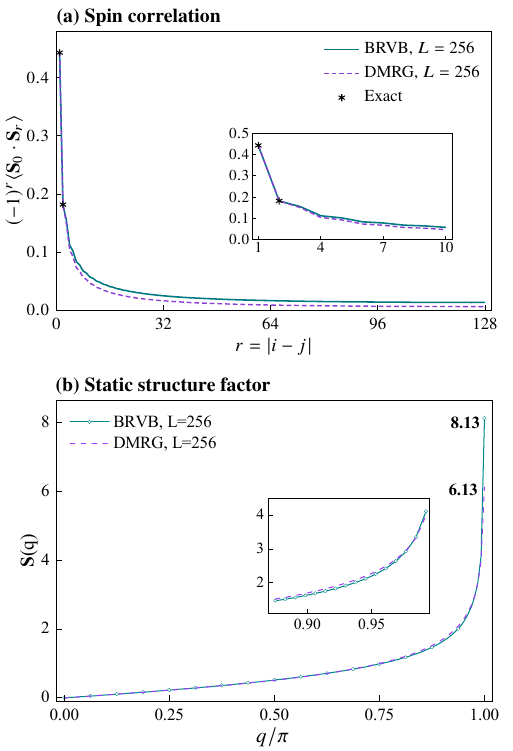}
\caption{Comparison of (a) the staggered spin correlation function and (b) the static spin structure factor for the spin-$1/2$ Heisenberg chain. Both BRVB and finite DMRG results are obtained on a periodic chain of $L=256$ sites. The maximum bond dimension in DMRG is $\chi=448$. The stars in (a) mark the exact infinite-chain values at $r=1$ and~2.}
\label{fig:half-static}
\end{figure}

For $S=1/2$, Gutzwiller projection enforces the constraint of exactly one boson per site. Optimizing the Gutzwiller-projected RVB state yields a variational energy per site of $\varepsilon^{\mathrm{GP}}\simeq -0.441859(34)J$, with a relative error of $r=0.2935(76)\%$ compared with the Bethe ansatz energy of the $L=256$ chain. The optimized state has an energy variance of $\sigma^2\simeq 2.33(14)\times 10^{-3}J^2$ for the $L=256$ chain, and the estimated upper bound on its squared overlap with the exact ground state is thus [Eq.~\eqref{eq:overlap-bound}]
\begin{equation}\label{eq:half-bound}
P_{0}(256)\lesssim 84.3(10)\%
\end{equation}
A direct calculation gives $P_{0}(32)\simeq 98.18\%$. Assuming again the exponential size dependence $P_{0}(L)=\exp(-L/\xi)$, we find $P_0(256)\simeq [P_{0}(32)]^8\simeq 86.3\%$, consistent with the assumption that the above upper bound is almost saturated on the $L=256$ chain. While such an accuracy is not as high as that of the $S=1$ and $S=2$ Heisenberg chains, it is nevertheless rather satisfactory by the standard of variational studies. The optimized RVB state also captures qualitatively well the ground-state spin correlations. Shown in Fig.~\ref{fig:half-static} is the comparison of the spin correlation function and the static spin structure factor with the results obtained from finite-chain DMRG simulations. We note that while the short-range spin correlation is well captured by the optimized bosonic RVB state, it nevertheless overestimates the long-range antiferromagnetic spin correlation of the spin-$1/2$ Heisenberg chain. Correlations between valence bonds can partially remedy this discrepancy. For the $L=256$ chain, Lin \textit{et al.}~\cite{Bond} obtained a variational energy per site of $-0.44306J$ by optimizing all bond-pair correlation factors ($r_{\max}=L/2-1$) in their correlated amplitude-product (CAP) state. Their data in Fig.~21 of Ref.~\cite{Bond} give a staggered spin structure factor of $S_{\mathrm{dot}}(\pi)\simeq 6.9$ for the same state.

\begin{figure*}[!t]
\begin{minipage}[t]{0.4825\linewidth}
\vspace{0pt}
\centering
\includegraphics[width=0.928\linewidth]{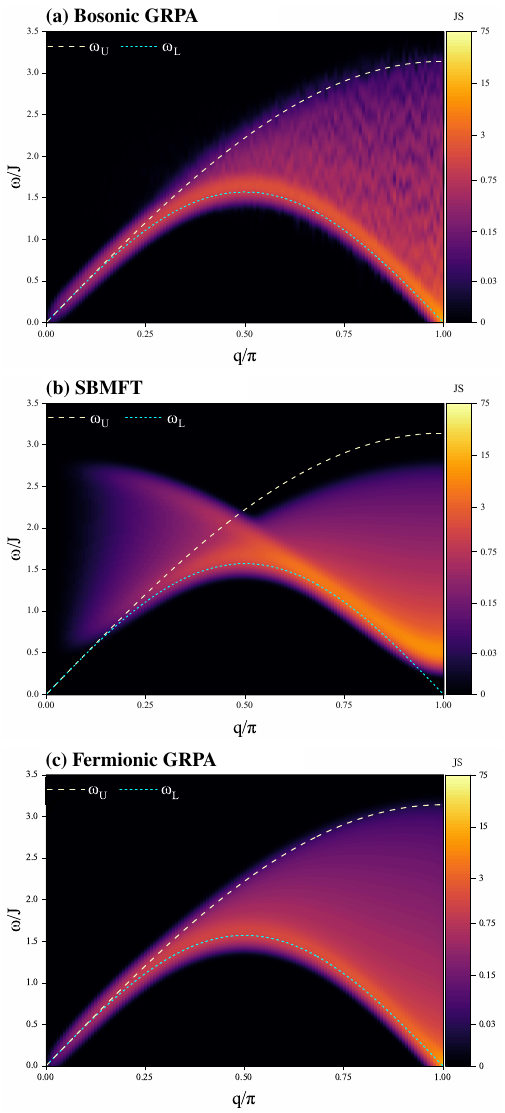}
\caption{Dynamical spin structure factor of the spin-$1/2$ Heisenberg chain calculated using (a) the GRPA based on bosonic RVB theory, (b) SBMFT, and (c) the GRPA based on fermionic RVB theory. The chain has $L=256$ sites and the Gaussian broadening is $\sigma_\omega=0.08J$. The exact lower and upper edges of the two-spinon continuum are $\omega_L$ and $\omega_U$, respectively [Eq.~\eqref{eq:spinon-edges}]~\cite{Cloizeaux,Karbach}.}
\label{fig:half-dynamics}
\end{minipage}\hfill
\begin{minipage}[t]{0.4825\linewidth}
\vspace{0pt}
\centering
\includegraphics[width=0.952\linewidth]{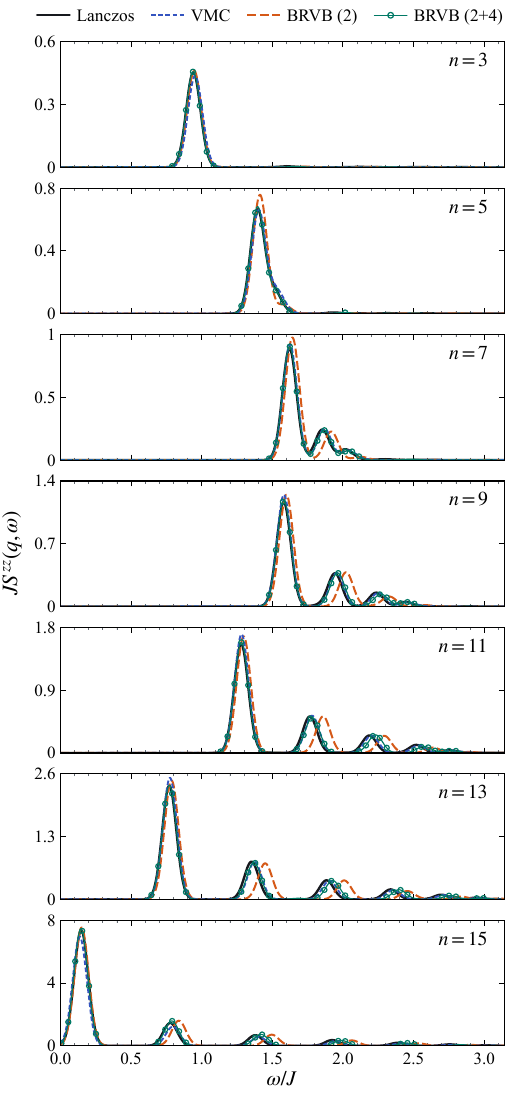}
\caption{Spin fluctuation spectra of the periodic spin-$1/2$ Heisenberg chain with $L=30$ sites at $q=2\pi n/L$. Each panel compares Lanczos, fermionic GRPA, and two bosonic GRPA calculations with the same optimized ground state. BRVB~(2) uses the two-spinon basis. BRVB~(2+4) also includes four-spinon basis with spinon distances spanning at most eight bonds ($R\leq 8$). All curves show $J S^{zz}(q,\omega)$ with Gaussian broadening $\sigma_\omega=0.05J$. The fermionic GRPA curves were digitized from Fig.~3 of Ref.~\cite{FerrariChain}.}
\label{fig:lanczos}
\end{minipage}
\end{figure*}

Motivated by the qualitative success of the bosonic RVB theory in describing the ground-state properties of the spin-$\frac{1}{2}$ Heisenberg chain, we now apply the GRPA to investigate its spin dynamics. Figure~\ref{fig:half-dynamics} compares the dynamical spin structure factor obtained from the GRPA theory on the $L=256$ chain with the predictions of both fermionic RVB theory and SBMFT~\cite{FerrariChain}.

As shown in Fig.~\ref{fig:half-dynamics}(a), the bosonic GRPA reproduces the main features of the exact spectrum~\cite{Mourigal,Karbach,Caux} remarkably well. In particular, it correctly predicts a gapless spectrum consisting entirely of a continuum of excitations. The lower and upper edges of the continuum obtained closely follow the exact boundaries of the two-spinon continuum of the Bethe ansatz solution~\cite{Cloizeaux,Karbach}, which spans the energy range of
\begin{equation}\label{eq:spinon-edges}
\omega_{L}(q)=\frac{\pi J}{2}|\sin q|\le \omega\le \pi J|\sin \frac{q}{2}|=\omega_{U}(q)
\end{equation}

Compared with SBMFT, the bosonic GRPA predicts a significantly more pronounced asymmetry in the distribution of spectral weight under reflection about $q=\pi/2$, indicative of stronger antiferromagnetic spin correlations in the Gutzwiller-projected RVB state. In particular, the intense spectral continuum beyond the upper edge of the two-spinon continuum as predicted by the SBMFT is totally removed in the spectra predicted by the bosonic GRPA theory.

\begin{figure}[!b]
\centering
\includegraphics[width=0.98\linewidth]{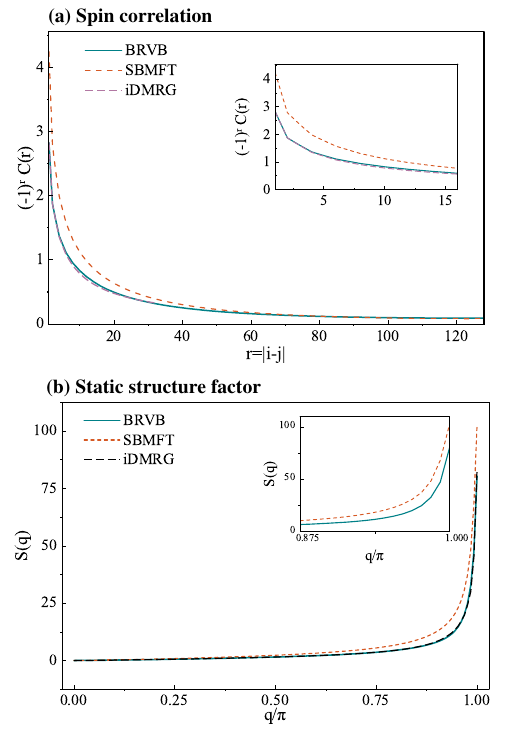}
\caption{Comparison of (a) the staggered spin correlation function and (b) the static spin structure factor for the spin-$3/2$ Heisenberg chain. BRVB and SBMFT results are obtained on a periodic chain with $L=256$ sites. The iDMRG correlations are for an infinite chain.}
\label{fig:three-halves-static}
\end{figure}

To examine the spectral features in greater detail, we compare in Fig.~\ref{fig:lanczos} the bosonic GRPA spectrum with the exact spectrum obtained by exact diagonalization on a finite chain of $L=30$ sites. The results of the GRPA calculations based on fermionic RVB theory~\cite{FerrariChain} are also included for comparison. As shown in the figure, the bosonic GRPA theory reproduces the spectral features of the exact solution quite well. We note that fermionic RVB theory remains slightly more accurate than its bosonic counterpart in describing the spin dynamics of the spin-$1/2$ Heisenberg chain. This may be related to the fact that a Gutzwiller-projected fermionic slave particle can faithfully capture the anti-phase domain-wall character of the elementary spinon excitation~\cite{LiWall}. It is worth emphasizing, however, that the spin-$1/2$ Heisenberg chain poses the most stringent test of bosonic RVB theory among the systems considered here. For higher-spin Heisenberg chains, bosonic RVB theory substantially outperforms its fermionic counterpart. Moreover, even for the spin-$1/2$ chain, the agreement between the bosonic GRPA and the exact results can be significantly improved by extending the variational subspace beyond the two-spinon sector to include multi-spinon excitations, as shown in Fig.~\ref{fig:lanczos}. Another promising avenue for improving the accuracy of the bosonic GRPA is to incorporate correlations between valence bonds into the variational ground-state wave function. This route will be attempted in future studies.

\begin{figure}[!b]
\centering
\includegraphics[width=0.98\linewidth]{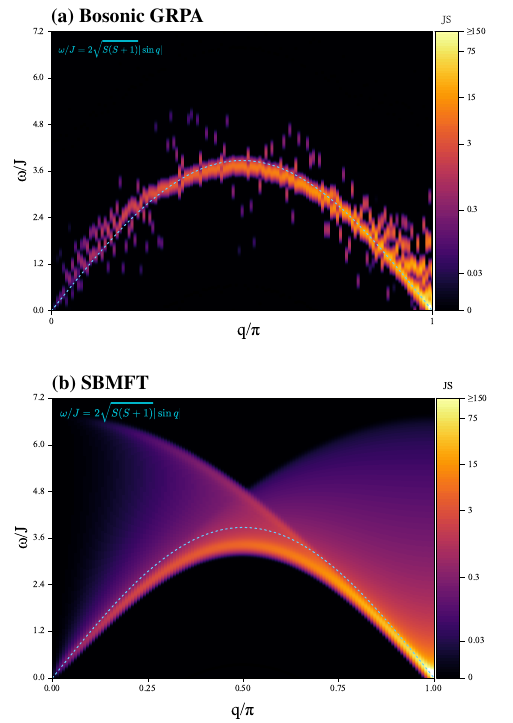}
\caption{Comparison of the dynamical spin structure factor computed from (a) the GRPA theory and (b) SBMFT for the $S=3/2$ Heisenberg chain with $L=256$ sites and Gaussian broadening $\sigma_\omega=0.08J$. The dashed curves show the dispersion predicted by the LSWT, Eq.~\eqref{eq:spin-wave}.}
\label{fig:three-halves-dynamics}
\end{figure}

For completeness, we extend the above analysis to the spin-$3/2$ Heisenberg chain. Solving the self-consistency equations yields $A\simeq 2.37826$ and $\lambda\simeq 3.36347J$. The mean-field ground-state energy per site is $\varepsilon^{\mathrm{MF}}\simeq -4.2421J$, which is almost exactly $3/2$ times the best available estimate of $\varepsilon^{\mathrm{ref}}\simeq -2.82833J$~\cite{Hallberg}. SBMFT predicts a finite spin gap of $\Delta_{\mathrm{spin}}\simeq 0.050252J$. Once again, enforcing the local occupancy constraint substantially improves the accuracy of bosonic RVB theory. The optimized Gutzwiller-projected RVB state yields a ground-state energy per site of $\varepsilon^{\mathrm{GP}}\simeq -2.827244(22)J$, corresponding to a relative error of only $r=0.03948(77)\%$ relative to the reference energy with the leading finite-size correction included. For the $L=256$ chain, the energy variance per site in the optimized state is found to be $\sigma^2\simeq 4.63(38)\times10^{-3}J^2$. We thus obtain the following upper bound [Eq.~\eqref{eq:overlap-bound}] on the squared overlap between the optimized RVB state and the exact ground state,
\begin{equation}\label{eq:three-halves-bound}
P_{0}(L=256)\lesssim 93.56(63)\%.
\end{equation}
A direct calculation for the $L=16$ chain yields a squared overlap of $P_0(L=16)\simeq 99.8559\%$. Assuming the exponential size dependence $P_0(L)=\exp(-L/\xi)$, this gives $P_{0}(256)\simeq [P_{0}(16)]^{16}\simeq 97.7\%$, consistent with the assumption that the upper bound obtained above is nearly saturated for the $L=256$ chain. The optimized RVB state also accurately reproduces the ground-state spin correlations. Figure~\ref{fig:three-halves-static} compares the spin correlation function and the static spin structure factor calculated in $|\mathrm{RVB}\rangle$ with the results obtained from iDMRG simulation. A comparison with the corresponding results for the spin-$1/2$ chain suggests that the accuracy of bosonic RVB theory improves with increasing $S$ for half-odd-integer-$S$ Heisenberg chains.

The dynamical spin structure factor of the $S=3/2$ Heisenberg chain computed from the GRPA theory on the optimized bosonic RVB state is shown in Fig.~\ref{fig:three-halves-dynamics}(a). The corresponding SBMFT prediction is also shown for comparison [Fig.~\ref{fig:three-halves-dynamics}(b)]. Enforcing the local occupancy constraint closes the spin gap predicted by SBMFT. The resulting spectrum consists entirely of a continuum of excitations, with no coherent magnon mode anywhere in the Brillouin zone. However, the edge singularity of the spectral continuum becomes more pronounced than its counterpart in the spin-$1/2$ Heisenberg chain. As a result, the spectral feature at the lower edge of the continuum increasingly resembles a coherent magnon mode, with a dispersion that closely follows the prediction of the LSWT, i.e., $E_{q}=2J\sqrt{S(S+1)}|\sin q|$. Again, we find that the spectral weight distribution becomes significantly more asymmetric with respect to the reflection about $q=\frac{\pi}{2}$ after the Gutzwiller projection.

In summary, our results suggest that the spin fluctuation spectrum of the half-odd-integer-$S$ Heisenberg chain consists entirely of a continuum of excitations. As $S$ increases, however, the singularity at the lower edge of the continuum becomes increasingly more pronounced, and the dispersion of this edge follows more closely the magnon dispersion predicted by LSWT. Thus, irrespective of the parity of $2S$, the spin fluctuation spectrum of the one-dimensional Heisenberg chain evolves continuously toward the same large-$S$ limit, in which LSWT predicts a magnon dispersion of the form $E_q=2J\sqrt{S(S+1)}|\sin q|$. The two cases differ subtly, however, in how they approach this limit. For integer-$S$ chains, a coherent magnon mode emerges over part of the Brillouin zone. For half-odd-integer-$S$ chains, the lower edge of the continuum becomes increasingly magnon-like, although no coherent magnon mode emerges at any finite $S$.

\subsection{The \texorpdfstring{spin-$1/2$}{spin-1/2}  antiferromagnetic Heisenberg model defined on the square lattice}\label{sec:square}
We conclude this section with a preliminary application of the bosonic RVB theory developed in this work to a two-dimensional system, the spin-$1/2$ square-lattice antiferromagnetic Heisenberg model (SQAFH). The spin-$1/2$ SQAFH has been extensively studied owing to its fundamental importance in quantum magnetism and its relevance to understanding the mechanism of high-temperature superconductivity in the cuprates~\cite{Lee}.

A comprehensive review of this vast body of literature is beyond the scope of the present work. We nevertheless note that, despite decades of intensive research, several issues concerning this model remain highly controversial. Perhaps the most prominent among them is the origin of the spectral anomaly near the $X=(\pi,0)$ point, a corner of the antiferromagnetic Brillouin zone (AFBZ). More specifically, LSWT predicts a strictly flat magnon dispersion along the AFBZ boundary. Inelastic neutron scattering experiments, however, reveal a roton-like minimum in the magnon dispersion near the $X$ point. This anomaly in the dispersion is accompanied by the emergence of substantial incoherent spectral weight at energies above the magnon mode in the vicinity of $X$. Correspondingly, the magnon quasiparticle weight at $X$ is strongly suppressed relative to that at other momenta along the AFBZ boundary~\cite{Piazza}.

These experimental observations have been partially reproduced by quantum Monte Carlo (QMC) simulations of the spin-$1/2$ SQAFH, in which stochastic analytic continuation was employed to extract the spectral function from imaginary-time correlation data~\cite{Shao,SAC}. Several scenarios involving the coupling of the magnon mode to either a multi-magnon continuum or a spinon continuum have been proposed to account for the spectral anomaly~\cite{Powalski,Piazza,Shao}. Fermionic RVB theory has also been attempted to understand the origin of such a spectral anomaly with limited success~\cite{FerrariSq}.

\begin{figure*}[!t]
\centering
\includegraphics[width=1\linewidth]{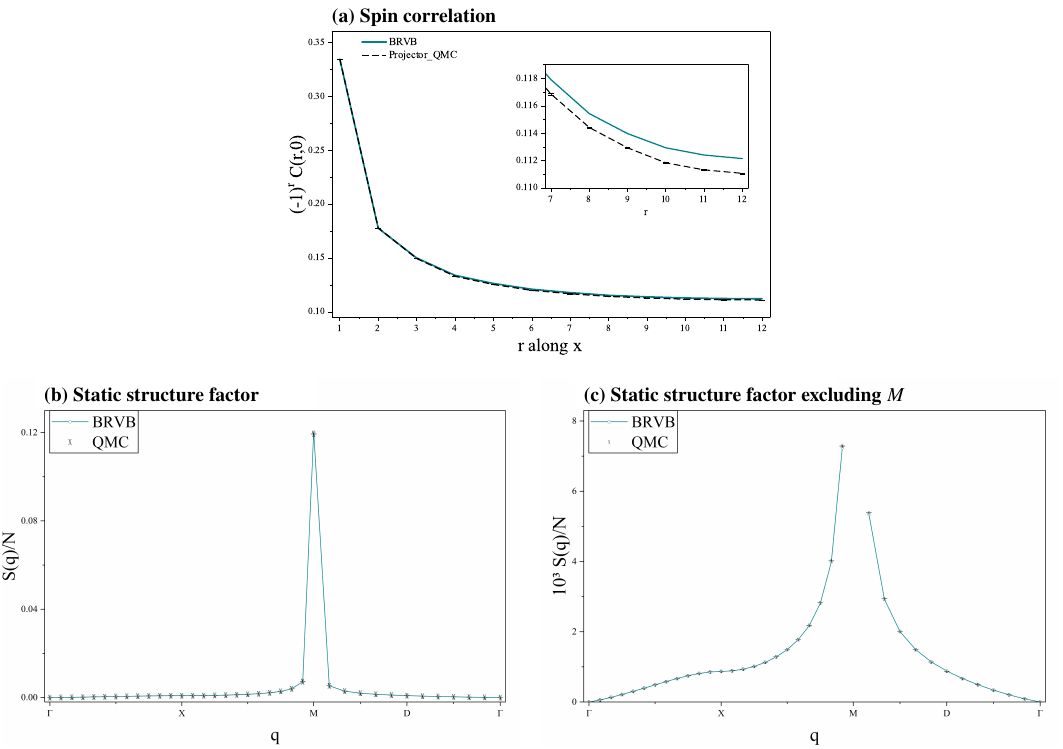}
\caption{Comparison of the spin correlation function and the static spin structure factor as computed from the optimized bosonic RVB state and from projector QMC on the $24\times24$ lattice for the spin-$1/2$ SQAFH. (a) Staggered spin correlations along $x$. (b) Static spin structure factor per site along $\Gamma$--$X$--$M$--$D$--$\Gamma$. (c) The same comparison with the $M$ point omitted and multiplied by a factor of $10^3$.}
\label{fig:square-static}
\end{figure*}

We now apply the bosonic RVB theory developed in this work to investigate the ground-state properties and spin dynamics of the spin-$1/2$ SQAFH. We begin with the SBMFT description. We introduce the following RVB order parameter on nearest-neighbor bonds of the square lattice,
 \begin{equation}\label{eq:square-ansatz}
A=\langle \hat{A}_{i,i+x}\rangle=\langle \hat{A}_{i,i+y}\rangle
\end{equation}
which we assume to be real and uniform. With this ansatz, the mean-field Hamiltonian of the SQAFH takes the form
 \begin{equation}\label{eq:square-mf}
H_{\mathrm{MF}}=-JA\sum_{i,\delta=x,y}(\hat{A}_{i,i+\delta}+\hat{A}^{\dagger}_{i,i+\delta})+\lambda\sum_{i,\alpha}b^{\dagger}_{i,\alpha}b_{i,\alpha}
\end{equation}
 A Fourier transform followed by a Bogoliubov transformation brings \(H_{\mathrm{MF}}\) into the diagonal form
 \begin{equation}\label{eq:square-diagonal}
H_{\mathrm{MF}}=\sum_{k,\alpha}E_{k}\beta^{\dagger}_{k,\alpha}\beta_{k,\alpha}+C
\end{equation}
 Here
 \begin{equation}\label{eq:square-spinon}
E_{\mathbf{k}}=\sqrt{\lambda^{2}-2(JA(\sin k_{x}+\sin k_{y}))^{2}}
\end{equation}
 is the mean-field dispersion of the spinon. $C$ is an irrelevant additive constant. The self-consistent equation for $A$ and the spinon number equation are given by
\begin{equation}\label{eq:square-saddle}
\begin{aligned}
A&=\frac{1}{2N}\sum_{\mathbf{k}}\frac{JA(\sin k_{x}+\sin k_{y})^{2}}{E_{\mathbf{k}}}\\
1&=\frac{1}{N}\sum_{\mathbf{k}}(\frac{\lambda}{E_{\mathbf{k}}}-1)
\end{aligned}
\end{equation}

Solving the self-consistency equations [Eq.~\eqref{eq:square-saddle}] in the thermodynamic limit yields $A\simeq 0.81879$ and $\lambda\simeq 2.31589J$. The mean-field ground-state energy per site is $\varepsilon^{\mathrm{MF}}\simeq -1.00563J$, which is remarkably close to $3/2$ times the best available estimate of $\varepsilon^{\mathrm{ref}}\simeq -0.669442J$~\cite{Sandvik26}. SBMFT predicts a gapless spinon spectrum. The staggered magnetization arising from spinon condensation is given by
\begin{equation}\label{eq:moment}
m_{s}\simeq0.303398
\end{equation}
This value is identical to that predicted by LSWT and is in close agreement with the best available numerical estimate of $m_s\simeq 0.30745$~\cite{Sandvik26}. SBMFT also predicts a coherent mode at the lower edge of the two-spinon continuum, whose dispersion coincides with the magnon dispersion predicted by LSWT with the Oguchi correction included~\cite{Auerbach,Oguchi}.

We now enforce the local spinon occupancy constraint through Gutzwiller projection. Our calculations are performed on a $24\times24$ cluster with periodic boundary conditions in both directions. The optimized variational ground-state energy per site is $\varepsilon^{\mathrm{GP}}\simeq-0.6692460(79)J$, with a relative error of only $r=0.0535(12)\%$ relative to the QMC energy of the same $24\times24$ cluster~\cite{Sandvik26}. The energy variance per site in the optimized state is also small, with $\sigma^2\simeq2.34(28)\times10^{-3}J^2$. We thus obtain an upper bound [Eq.~\eqref{eq:overlap-bound} with $L$ replaced by $24^2$] of
\begin{equation}\label{eq:square-bound}
P_{0}(L=24)\lesssim 96.94(39)\%
\end{equation}
on the squared overlap between the optimized RVB state and the exact ground state. A direct calculation for a $6\times6$ cluster yields a squared overlap of $P_{0}(L=6)\simeq99.88\%$, consistent with the assumption that the upper bound obtained above is nearly saturated for the $24\times24$ cluster. The optimized RVB state also accurately reproduces the ground-state spin correlations. Figure~\ref{fig:square-static} compares the spin correlation function and the static spin structure factor calculated in $|\mathrm{RVB}\rangle$ with the corresponding QMC results.

\begin{figure}[!t]
\centering
\includegraphics[width=0.945\linewidth]{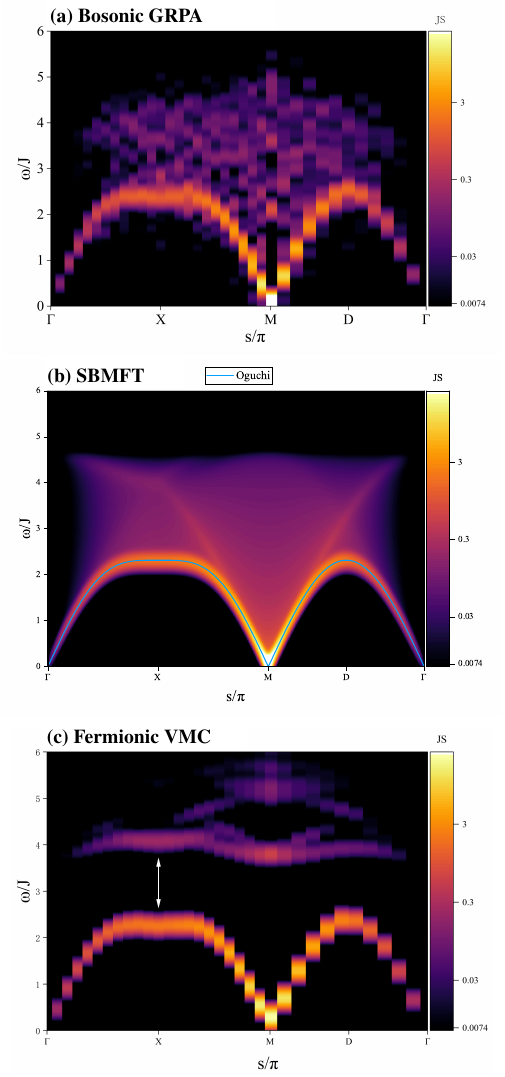}
\caption{Dynamical spin structure factor of the $S=1/2$ SQAFH along $\Gamma$--$X$--$M$--$D$--$\Gamma$. (a) Bosonic GRPA on $24\times24$ cluster. (b) SBMFT in the thermodynamic limit. (c) Fermionic GRPA on $22\times22$ cluster, from Fig.~3 of Ref.~\cite{FerrariSq}. The Gaussian broadening is $\sigma_\omega=0.10J$. Here $\Gamma=(0,0)$, $X=(\pi,0)$, $M=(\pi,\pi)$, and $D=(\pi/2,\pi/2)$.}
\label{fig:square-dynamics}
\end{figure}

Starting from the optimized variational ground state, we now apply the GRPA to compute the spin fluctuation spectrum. Figure~\ref{fig:square-dynamics} compares the GRPA spectrum along the high-symmetry path $\Gamma$--$X$--$M$--$D$--$\Gamma$ in the Brillouin zone with the corresponding SBMFT prediction.

In marked contrast to our findings for the one-dimensional Heisenberg chains, the GRPA spectrum of the SQAFH bears a remarkable resemblance to that predicted by SBMFT. As our preceding analysis suggests, however, this apparent agreement is largely superficial and masks fundamental differences in the underlying physics.

\begin{figure}[!t]
\centering
\includegraphics[width=0.98\linewidth]{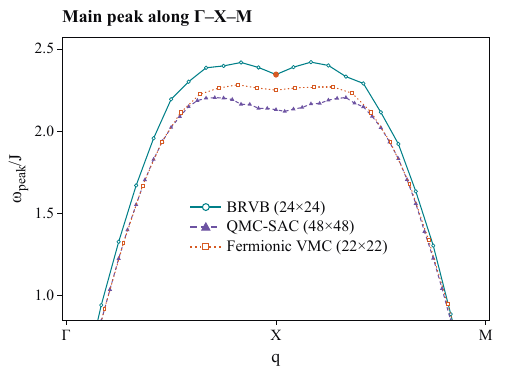}
\caption{Comparison of the magnon dispersion along the $\Gamma$--$X$--$M$ line. The BRVB main peak is obtained on $24\times24$ cluster with Gaussian broadening $\sigma_\omega=0.10J$. The QMC--SAC and fermionic GRPA results are for $48\times48$ and $22\times22$ cluster, respectively~\cite{Shao,FerrariSq}.}
\label{fig:roton}
\end{figure}

\begin{figure}[!t]
\centering
\includegraphics[width=0.98\linewidth]{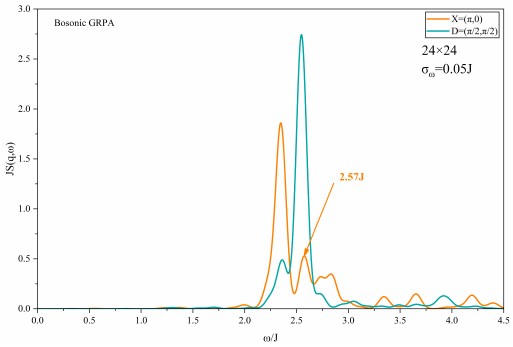}
\caption{Comparison of the spin fluctuation spectrum at $X=(\pi,0)$ and $D=(\pi/2,\pi/2)$ on the antiferromagnetic zone boundary. The bosonic GRPA calculation is done on a $24\times24$ cluster with Gaussian broadening $\sigma_\omega=0.05J$.}
\label{fig:xd}
\end{figure}

A closer inspection of Fig.~\ref{fig:square-dynamics} reveals that the bosonic GRPA correctly reproduces the roton-like minimum in the magnon dispersion near the $X$ point. Figure~\ref{fig:roton} compares the magnon dispersions along the $\Gamma$--$X$--$M$ path obtained from the bosonic and fermionic formulations of the GRPA with that extracted from QMC simulations~\cite{Shao,FerrariSq}. Although both formulations of the GRPA reproduce the roton-like minimum near $X$, the minimum predicted by the bosonic GRPA is deeper. Figure~\ref{fig:xd} compares the spin fluctuation spectrum at $X$ and $D=(\pi/2,\pi/2)$, namely an end point and the midpoint of one edge of the AFBZ. As is evident from the figure, the spectral weight of the coherent magnon mode is strongly suppressed in the vicinity of $X$. We attribute this suppression to the transfer of spectral weight from the coherent magnon mode to the incoherent continuum above it. 

Another important distinction between the two formulations of the RVB theory concerns the onset of the incoherent continuum. In the bosonic GRPA, the continuum extends all the way down to the magnon energy. On the other hand, the incoherent continuum as predicted by the fermionic GRPA is separated from the coherent magnon mode by a substantial energy gap. Such a behavior is inconsistent with the result of either the inelastic neutron scattering measurement~\cite{Piazza} or the QMC simulation~\cite{Shao}. We believe that the origin of this distinction lies in the different mechanisms by which long-range antiferromagnetic order is established in the two RVB formulations. In the fermionic RVB theory, the description of long-range antiferromagnetic order requires the introduction of a magnetic order parameter that explicitly breaks spin-rotational symmetry and opens a gap in the fermionic spinon spectrum. We attribute the energy separation between the coherent magnon mode and the incoherent continuum to the opening of this spinon gap. In the bosonic RVB theory, by contrast, the development of long-range antiferromagnetic correlations is accompanied by a progressive reduction of the spinon gap, which eventually closes upon Bose condensation of the spinons. This provides a natural explanation for why the incoherent continuum extends all the way down to the magnon energy in the bosonic GRPA.

We emphasize that our GRPA spectra are computed directly in the real-frequency domain, thereby avoiding the uncertainties associated with the ill-posed problem of numerically continuing imaginary-time QMC data to real frequencies~\cite{SAC}. Our calculations for the spin-$1/2$ SQAFH are nevertheless preliminary. More extensive calculations are needed to resolve the fine structure of the spectral anomaly near the $X$ point and, in particular, to achieve a more accurate description of both the magnon dispersion and the distribution of spectral weight within the continuum. This will require increasing the Monte Carlo sample size, studying larger lattices, and extending the variational basis beyond the two-spinon sector. We leave these more extensive calculations for future work.

\section{Conclusions and Discussions}\label{sec:conclusion}
In this work we have developed a general framework to compute the ground-state properties and the dynamical behaviors of quantum antiferromagnets based on the Bosonic RVB theory. We find that while the conventional SBMFT fails to predict correctly these properties in most situations, a variational description based on Gutzwiller projection of the mean-field ground state and the mean-field excitations of the SBMFT yields remarkably accurate results. Our results indicate that the deficiencies of the SBMFT should be mainly attributed to the relaxation of the local occupancy constraint of the bosonic spinons, which is responsible for the absence of their rigidity in such a mean-field treatment.

In our framework, the ground state of a quantum antiferromagnet is described by an RVB state constructed from Gutzwiller projection of the mean-field ground state of the SBMFT, which takes the form of a coherent state of Bosonic spinon pairs. Once the RVB state has been optimized, we compute the spin dynamics within the GRPA by diagonalizing the Hamiltonian in the variational subspace spanned by the Gutzwiller-projected mean-field excited states. A key advantage of this variational approach is that, at each momentum, both the integrated spectral weight and the center of gravity of the spectrum are consistent with the corresponding expectation values evaluated in the optimized ground state [Eqs.~\eqref{eq:zeroth-moment} and~\eqref{eq:first-moment}]. We have also developed efficient Monte Carlo algorithms for both the ground-state optimization and the GRPA calculations. A further advantage of bosonic RVB theory is that it provides a unified description of antiferromagnetic Heisenberg models with arbitrary spin $S$. Our results also indicate that the accuracy of the theory improves with increasing $S$. 

We have applied this theoretical framework to two prototypical quantum antiferromagnets. The first is the antiferromagnetic Heisenberg spin chains. Conventional SBMFT fails to capture the essential features of both the ground state and the spin dynamics of this system. In particular, it fails to distinguish between Heisenberg chains with integer and half-odd-integer spins. In particular, it fails to capture the symmetry-protected topological order exemplified by the $S=1$ Haldane phase. It also fails to predict the emergence of coherent magnon modes in integer-spin chains. Once the local occupancy constraint is enforced through Gutzwiller projection, however, bosonic RVB theory provides a remarkably accurate description of both the ground-state properties and the spin dynamics of Heisenberg chains, irrespective of the parity of $2S$ (Table~\ref{tab:1d_summary}). 

As a preliminary application of our framework to two-dimensional systems, we have also investigated the spin-$1/2$ SQAFH. We find that the GRPA successfully reproduces both the roton-like minimum in the magnon dispersion near the $X$ point and the accompanying transfer of spectral weight from the coherent magnon mode to the incoherent continuum above it.
Different from the prediction of the fermionic RVB theory, the bosonic GRPA theory predicts that the continuum extends all the way down to the magnon energy, a feature that is consistent with the result of both the inelastic neutron scattering measurement and the QMC simulation.

The theoretical framework developed here can be applied to a broad range of other problems in quantum antiferromagnetism. A particularly promising direction is the study of quantum critical dynamics in unfrustrated and weakly frustrated quantum antiferromagnets. For unfrustrated systems, examples of particular interest include the deconfined quantum critical points in $J$-$Q$-type models~\cite{SandvikJQ,JQ} and the quantum critical points in bilayer quantum antiferromagnets on various bipartite lattices~\cite{Bilayer}. For weakly frustrated systems, a natural application is to study the evolution of the spin excitation spectrum near the loss of Néel order in the spin-$1/2$ $J_{1}-J_{2}$ Heisenberg model on the square lattice~\cite{FerrariSq,Qian}. Several studies have found evidence for an intervening quantum spin liquid~\cite{J1J2,WangSandvikJ1J2,NomuraImadaJ1J2,LiuJ1J2}. Although the model itself is frustrated, the variational ground state in the Néel-ordered phase can be sampled without encountering a sign problem. We therefore expect the loop-gas algorithm to remain efficient as the quantum critical point is approached from the Néel-ordered side.

Another promising application of our framework is the study of spectral anomalies in the magnetically ordered phases of various quantum antiferromagnets. Our preliminary investigation of the spin-$1/2$ SQAFH provides one such example and clearly warrants further investigation. Another system of particular interest is the spin-$1/2$ HQAFH, which exhibits a much more pronounced spectral anomaly near the $K$ points of the Brillouin zone~\cite{Honey,Gu,HoneyK}, as evidenced by recent inelastic neutron scattering measurements on the spin-$1/2$ HQAFH candidate material YbCl$_{3}$~\cite{SalaK}. The microscopic origin of this anomaly remains elusive.

Furthermore, our theoretical framework can be readily extended to systems with broken translational symmetry, allowing us to investigate the effects of impurities and boundaries on local spin dynamics. A particularly intriguing problem in this context is the dynamics of fractionalized spins at the ends of open one-dimensional Heisenberg chains~\cite{AKLT,WhiteHuse}.

Although we have relied primarily on the loop-gas algorithm for Monte Carlo sampling, direct sampling in the Ising basis through the evaluation of matrix permanents remains feasible for small systems. This alternative is particularly useful for strongly frustrated systems, where the sign problem likewise restricts the applicability of the loop-gas algorithm to relatively small systems. Even with these limitations on system size, our theoretical framework has several promising applications. One example is the study of frustrated one-dimensional quantum antiferromagnets, for which finite-size effects are generally less severe. Our framework can also be applied to small two-dimensional clusters to provide physical insight into numerical results obtained from exact diagonalization. A particularly interesting example in this respect is the spin-$1/2$ Heisenberg antiferromagnet on the triangular lattice. In our previous work~\cite{ZhangLi}, we found that the bosonic RVB state provides a highly accurate description of its ground state. It would be interesting to investigate whether the GRPA based on such an RVB state can reproduce the roton-like minimum in the magnon dispersion near the $M$ point~\cite{ZhengTri,Ito,FerrariTri,ZhangTriRVB} and whether Gutzwiller projection can indeed eliminate the spurious quadratically dispersing mode predicted by SBMFT~\cite{ZhangLi}.

Finally, we note that the GRPA calculations presented thus far, apart from BRVB (2+4) in Fig.~\ref{fig:lanczos}, have been restricted to the two-spinon sector. Extending the variational basis to include multi-spinon excitations is straightforward and should be particularly beneficial for improving the description of the spectral continuum. However, a naive enlargement of the variational subspace poses two problems. First, many of the additional basis vectors may have very small norms or be nearly linearly dependent on the existing basis vectors, thereby exacerbating the numerical instability of the calculations. Second, the rapid growth in the dimensionality of the variational subspace would substantially increase the computational cost of the GRPA calculations. A judicious truncation of the variational basis is therefore essential. Since we employ a real-space basis in our GRPA calculations, a natural truncation scheme is to impose a cutoff on the spatial separation between spinons. For a fixed cutoff, the dimensionality of the truncated variational subspace grows only linearly with the system size, making it feasible to systematically control the accuracy of the calculations by progressively increasing the cutoff. We have tested this truncation scheme by incorporating four-spinon excitations into our GRPA calculation of the spin dynamics of a spin-$1/2$ Heisenberg chain with $L=30$ sites. As shown in Fig.~\ref{fig:lanczos}, the inclusion of four-spinon states substantially improves the agreement with the exact spectrum. We leave more extensive applications of this scheme for future work.

\begin{acknowledgments}
We acknowledge the support from the National Natural Science Foundation of China (Grant No.~12274457).
We used TeNPy (version 1.1.1)~\cite{TeNPy} for our finite-chain DMRG and infinite-chain iDMRG calculations. We acknowledge the use of AI tools to assist with code debugging, test calculations on small systems, and literature searches. We take full responsibility for the content, results, and conclusions of this manuscript.
\end{acknowledgments}

\appendix

\section{Spectral sum rules in the GRPA}\label{sec:sum-rules}
In this Appendix, we prove that the dynamical spin structure factor computed within the GRPA satisfies both the zeroth- and first-moment sum rules evaluated in the variational ground state.

Let $\mathcal{V}$ denote the variational subspace spanned by the Gutzwiller-projected two-spinon states $\{|\alpha\rangle\}$, and let $\mathcal{P}$ denote the orthogonal projector onto this subspace. Since the variational eigenstates $\{|\phi^{(k)}\rangle\}$ form a complete orthonormal basis of $\mathcal{V}$, we have
\begin{equation}\label{eq:projector}
\mathcal{P}=\sum_{k}|\phi^{(k)}\rangle \langle\phi^{(k)}|.
\end{equation}
On the other hand, it follows directly from Eq.~\eqref{eq:projected-flip} that
\begin{equation}\label{eq:source-state}
|\Phi\rangle=s_{\mathbf{q}}^{+}|\mathrm{RVB}\rangle
=\sum_{\alpha}\Phi_{\alpha}(\mathbf{q})|\alpha\rangle\in\mathcal{V}.
\end{equation}
Consequently,
\begin{equation}\label{eq:source-in-subspace}
\mathcal{P}|\Phi\rangle=|\Phi\rangle.
\end{equation}
The zeroth moment of the dynamical spin structure factor is thus given by
\begin{equation}\label{eq:proof-zero}
\begin{aligned}
\int d\omega\,S(\mathbf q,\omega)
&=\sum_{k}|\langle\phi^{(k)}|\Phi\rangle|^2\\
&=\sum_{k}\langle\Phi|\phi^{(k)}\rangle
\langle\phi^{(k)}|\Phi\rangle\\
&=\langle\Phi|\mathcal P|\Phi\rangle\\
&=\langle\Phi|\Phi\rangle\\
&=\langle\mathrm{RVB}|s_{-\mathbf q}^{-}
s_{\mathbf{q}}^{+}|\mathrm{RVB}\rangle\\
&=S_{\mathbf{q}},
\end{aligned}
\end{equation}
which proves Eq.~\eqref{eq:zeroth-moment}.

To establish the first-moment sum rule, we note that the generalized eigenvalue equation in Eq.~\eqref{eq:gevp} can be equivalently written as
\begin{equation}\label{eq:projected-eigenproblem}
\langle\alpha|H|\phi^{(k)}\rangle=E_{k}\langle\alpha|\phi^{(k)}\rangle
\end{equation}
for all $|\alpha\rangle\in\mathcal{V}$. It follows that
\begin{equation}\label{eq:projected-hamiltonian}
\mathcal{P} H\mathcal{P}|\phi^{(k)}\rangle=E_{k}|\phi^{(k)}\rangle.
\end{equation}
The Hamiltonian projected onto the variational subspace therefore admits the following spectral decomposition,
\begin{equation}\label{eq:decomposition}
\mathcal{P} H\mathcal{P}=\sum_{k} E_{k}|\phi^{(k)}\rangle \langle\phi^{(k)}|.
\end{equation}
Using Eqs.~\eqref{eq:projector}, \eqref{eq:source-in-subspace}, and~\eqref{eq:decomposition}, we obtain
\begin{equation}\label{eq:proof-first}
\begin{aligned}
&\int d\omega\,\omega S(\mathbf q,\omega)\\
={}&\sum_{k}(E_{k}-E_{g})|\langle\phi^{(k)}|\Phi\rangle|^2\\
={}&\langle\Phi|\mathcal{P} H\mathcal{P}|\Phi\rangle
-E_{g}\langle\Phi|\mathcal P|\Phi\rangle\\
={}&\langle\Phi|H|\Phi\rangle
-E_{g}\langle\Phi|\Phi\rangle.
\end{aligned}
\end{equation}
Combining Eqs.~\eqref{eq:proof-zero} and~\eqref{eq:proof-first}, we arrive at
\begin{equation}\label{eq:proof-centroid}
\boxed{
\frac{\int d\omega\,\omega S(\mathbf q,\omega)}
{\int d\omega\,S(\mathbf q,\omega)}
=
\frac{\langle\Phi|H|\Phi\rangle}
{\langle\Phi|\Phi\rangle}-E_{g}
}
\end{equation}
for all momenta with nonvanishing spectral weight, which proves Eq.~\eqref{eq:first-moment}. We emphasize that the above derivation relies only on the fact that the variational subspace contains the bare spin-flip excitation $s_{\mathbf q}^{+}|\mathrm{RVB}\rangle$ [Eq.~\eqref{eq:source-state}] and that the Hamiltonian is diagonalized within this subspace. In particular, neither the exactness of the variational ground state nor the completeness of the variational subspace in the full physical Hilbert space is required.

It is instructive to examine how the truncation of the variational subspace affects the higher-order spectral moments. While the zeroth and first moments of the spectrum are entirely determined by the variational ground state, the second and higher moments generally depend on the choice of the variational subspace. To see this, let us introduce $\widetilde{H}=H-E_{g}$. The second moment of the spectrum computed within the GRPA is given by
\begin{equation}\label{eq:grpa-second}
\begin{aligned}
M_{2}^{\mathrm{GRPA}}(\mathbf{q})
&=\int d\omega\,\omega^{2} S(\mathbf{q},\omega)\\
&=\sum_{k}(E_{k}-E_{g})^{2}|\langle\phi^{(k)}|\Phi\rangle|^{2}\\
&=\langle\Phi|(\mathcal{P}\widetilde{H}\mathcal{P})^{2}
|\Phi\rangle\\
&=\langle\Phi|\widetilde{H}\mathcal{P}\widetilde H|\Phi\rangle,
\end{aligned}
\end{equation}
where we have used the fact that $\mathcal{P}^{2}=\mathcal{P}$ and $\mathcal{P}|\Phi\rangle=|\Phi\rangle$. On the other hand, the corresponding second moment evaluated directly in the variational ground state is given by
\begin{equation}\label{eq:exact-second}
\begin{aligned}
M_{2}^{\mathrm{var}}(\mathbf{q})
&=\langle\mathrm{RVB}|s_{-\mathbf{q}}^{-}\widetilde{H}^{2}s_{\mathbf{q}}^{+}|\mathrm{RVB}\rangle\\
&=\langle\Phi|\widetilde{H}^{2}|\Phi\rangle.
\end{aligned}
\end{equation}
The difference between these two expressions [Eqs.~\eqref{eq:grpa-second} and~\eqref{eq:exact-second}] is thus given by
\begin{equation}\label{eq:lost-moment}
\begin{aligned}
&M_{2}^{\mathrm{var}}(\mathbf{q})
-M_{2}^{\mathrm{GRPA}}(\mathbf{q})\\
={}&\langle\Phi|\widetilde{H}(1-\mathcal{P})\widetilde{H}|\Phi\rangle\\
={}&\left\|(1-\mathcal{P})H|\Phi\rangle\right\|^{2}\\
\geq{}&0.
\end{aligned}
\end{equation}
The equality holds if and only if $H|\Phi\rangle$ lies entirely within the variational subspace.

Since both the integrated spectral weight and the center of gravity of the spectrum are preserved by the GRPA, Eq.~\eqref{eq:lost-moment} implies that the truncation of the variational subspace generally leads to an underestimate of the spectral width, as measured by the second central moment, relative to that implied by the variational ground state. An important consequence of Eq.~\eqref{eq:lost-moment} is that the second spectral moment can be systematically improved by enlarging the variational subspace. More specifically, suppose that we extend the original variational subspace $\mathcal{V}$ to a larger subspace $\mathcal{V}'\supseteq\mathcal{V}$, while keeping the variational ground state unchanged. Denoting the orthogonal projector onto $\mathcal{V}'$ by $\mathcal{P}'$, we have
\begin{equation}\label{eq:nested-spaces}
\begin{aligned}
&M_{2}^{\mathrm{GRPA}}(\mathbf{q};\mathcal{V}')
-M_{2}^{\mathrm{GRPA}}(\mathbf{q};\mathcal{V})\\
={}&\langle\Phi|H(\mathcal{P}'-\mathcal{P})
H|\Phi\rangle\\
={}&\left\|(\mathcal{P}'-\mathcal{P})H|\Phi\rangle
\right\|^{2}\\
\geq{}&0.
\end{aligned}
\end{equation}
Thus, enlarging the variational subspace systematically reduces or leaves unchanged the discrepancy in the second spectral moment, while preserving both the integrated spectral weight and the center of gravity of the spectrum. This observation provides a theoretical motivation for extending the variational basis beyond the two-spinon sector to include four-spinon and higher-order multi-spinon excitations, particularly for a more accurate description of the spectral weight distribution within the continuum.

\onecolumngrid
\section{A Collection of Numerical Data}\label{sec:numerics}

\begin{table}[!h]
\caption{Results for periodic Heisenberg chains with $N=256$ sites. Energies per site and spin gaps are in units of $J$, and the energy variance per site $\sigma^2$ is in units of $J^2$. The reference rows give thermodynamic-limit estimates~\cite{Hulthen,WhiteHuse,Hallberg,Scholl,Todo,Ueda}. For the relative energy error $r$ and the estimated upper bound $P_0^{\mathrm{max}}$ on the squared overlap [Eq.~\eqref{eq:overlap-bound}], we use the $N=256$ Bethe ansatz energy for $S=1/2$, the leading finite-size correction to the bulk energy for $S=3/2$, and the bulk energies for integer spins. Parentheses on BRVB results give one statistical standard error. The spin gaps listed for half-odd-integer-spin chains were obtained by extrapolation to the thermodynamic limit.}
\label{tab:1d_summary}
\centering
\renewcommand{\arraystretch}{1.15}
\begin{tabular*}{0.98\linewidth}{@{\extracolsep{\fill}}lcccc@{}}
\toprule
$S$ & $1/2$ & $1$ & $3/2$ & $2$ \\
\midrule
$E_{\mathrm{BRVB}}$ & $-0.441859(34)$ & $-1.400754(13)$ & $-2.827244(22)$ & $-4.760754(13)$ \\
$E^{\mathrm{ref}}$ & $-0.443147$ & $-1.401484$ & $-2.828330$ & $-4.761248(1)$ \\
$r$ (\%) & $0.2935(76)$ & $0.05211(90)$ & $0.03948(77)$ & $0.01037(27)$ \\
$10^3\sigma^2$ & $2.33(14)$ & $3.29(33)$ & $4.63(38)$ & $3.64(33)$ \\
$P_0^{\mathrm{max}}$ (\%) & $84.3(10)$ & $96.02(38)$ & $93.56(63)$ & $98.32(18)$ \\
$\Delta_{\mathrm{spin}}$ & $0$ & $0.4092(23)$ & $0$ & $0.087$ \\
$\Delta_{\mathrm{spin}}^{\mathrm{ref}}$ & $0$ & $0.4105$ & $0$ & $0.0892$ \\
\bottomrule
\end{tabular*}
\end{table}
\twocolumngrid

\end{document}